\documentclass[11pt]{article}
\usepackage{amsmath}
\usepackage{graphicx,psfrag,epsf}
\usepackage{enumerate}
\usepackage{psfrag,epsf}
\usepackage{url} % not crucial - just used below for the URL
\usepackage{amsmath,amssymb,amsfonts,amsthm,mathtools,mathrsfs}
\DeclareFontFamily{U}{rsfs}{}
\DeclareFontShape{U}{rsfs}{m}{n}{<-> s * rsfs10}{}
\usepackage{subcaption}

\usepackage{bm,bbm}
\usepackage{color,float}
\usepackage{algorithm,algpseudocode}
\usepackage[symbol]{footmisc}
\usepackage{scalefnt}
\usepackage{authblk} % author and affiliations
\usepackage{multirow,centernot}
\usepackage{booktabs} % tabelas das aplicacoes (toprule/midrule/bottomrule)
\usepackage[colorlinks=true, citecolor=blue, urlcolor=blue]{hyperref}
\usepackage{natbib}
\usepackage{dsfont}
\usepackage[title]{appendix}
\usepackage{newtxtext,newtxmath} % Times Roman fonts (text and math)
\usepackage[version=4]{mhchem} % for \ce macro
\usepackage[left=1in,top=1.1in,right=0.5in,bottom=1in]{geometry}

\theoremstyle{definition}

\newtheorem{theorem}{Theorem}[section]

\newtheorem{definition}{Definition}[section]

\newtheorem{remark}[theorem]{Remark}
\makeatletter
\def\@seccntformat#1{\@ifundefined{#1@cntformat}%
	{\csname the#1\endcsname\quad}%      default
	{\csname #1@cntformat\endcsname}%    enable individual control
}
\makeatother

\newif\ifShowComments
\ShowCommentstrue
\def\strutdepth{\dp\strutbox}
\def\druk#1{\strut\vadjust{\kern-\strutdepth
        {\vtop to \strutdepth{%
                \baselineskip\strutdepth\vss
                        \llap{\hbox{#1}\quad}\null}}}}

\title{\bf Ratio-based asymmetric unit distributions from transformed correlated Gumbel variables}
 \author{
 \text{Roberto Vila}$^{1}$, %\thanks{Corresponding author: RV, email: rovig161@gmail.com},
 \, 
 \text{Felipe Quintino}$^{1}$\thanks{Corresponding author: felipes.quintino2@gmail.com} \, and \, 
 \text{Peter Z\"ornig}$^{1}$
 \\
 {\small $^{1}$ Department of Statistics, University of Brasilia, Brasilia, 70910-900, Brazil}
 }
\date{}                     %% if you don't need date to appear
\begin{document}
	\maketitle 	
	\begin{abstract}
This paper introduces and studies a flexible class of probability distributions defined on the unit interval based on transformed correlated Gumbel variables. Starting from a stochastic representation involving differences of correlated Gumbel random variables, several extensions are proposed through power transformations, size-biased constructions, truncation mechanisms, and density tilting. These include the symmetric unit-Gumbel, skewed unit-Gumbel, extended unit-Gumbel, exponentially tilted unit-Gumbel, size-biased unit-Gumbel, and bimodal unit-Gumbel distributions. For each model, we derive stochastic representations, probability density functions, and quantile functions. The proposed framework preserves tractability while offering increased shape flexibility, allowing for skewness, tail control, and bimodality. These features make the new families attractive for modeling data restricted to the unit interval, with potential applications in reliability, finance, and environmental studies. To highlight the applicability of our results, the performance of the models is evaluated through modeling four real-life datasets.
	\end{abstract}

%	\tableofcontents

\section{Introduction}

%\label{sec:1}

The Gumbel distribution was introduced in \cite{Gumbel1935valeurs} and arises as a limit distribution of a partial maximum of independent and identically distributed random variables.
This distribution has been extensively studied since its introduction and has applications in several areas, including hydrology (floods), extreme meteorological phenomena, the study of material resistance, and finance (cf. \cite{Gumbel1941return} and \cite{Elshamy1992}). More recently, \cite{Alzaghal2025new} reviewed several Gumbel generalizations and proposed new unimodal and bimodal Gumbel families.

Probability models capable of handling data with unit support have garnered considerable attention in recent years, particularly in statistical research. 
In addition to the well-known Beta and Kumaraswamy \citep{Kumaraswamy1980generalized} models, several recent unit models have been proposed, including logit-normal \citep{Johnson1949systems}, unit-Weibull \citep{Mazucheli2018unit}, the unit-Gompertz \citep{Mazucheli2019unit}, unit-inverse Gaussian \citep{Ghitany2019unit}, unit-Gumbel type II \citep{Shafiq2023flexible}, Gumbel-logistic unit \citep{Stojanovic2024Gumbel}, the unit bimodal Birnbaum-Saunders (UBBS) \citep{MartinezFlorez2024unit}, UBBS1 \citep{Vila24unitbs}, bimodal beta \citep{Vila24bimodalrates} and unit-Fr\'echet \citep{Vila2025novel} distributions.

Models for unit data can naturally be constructed from ratios of random variables. Ratios of independent extreme value distributions are found in \cite{NadarajahKotz06}, who studied the ratio of independent Fréchet random variables, and \cite{Bekker09}, who proposed the type I distribution of the ratio of independent Weibullized generalized beta-prime variables.
Concerning the ratio of correlated random variables, \cite{Vila2025novel} studied a novel unit distribution based on correlated Fréchet random variables.

Gumbel-based unitary models have also received considerable attention in statistical research in recent years. \cite{Arslan2023new} obtained a one-parameter unit-Gumbel distribution by applying a power of the logistic function to a Gumbel variable. The unit-Gumbel type-II distribution was introduced in \cite{Shafiq2023flexible} and generalized by \cite{Nagy2023power}. \cite{Stojanovic2024Gumbel} proposed the Gumbel–Logistic unit distribution. The above models were applied to maximum flood levels for rivers, core specimens from cross-sections of petroleum wells, telecommunications data, for estimating the unit capacity factor, and tensile strength of polyester fibers.

In this paper, we propose seven new families of Gumbel-based unit models. Each of them is capable of capturing inherent data structures. First, we construct the two-parameter symmetric unit-Gumbel (UG) model, which arises as a ratio distribution of correlated Gumbel random variables. Transformations are then applied to the UG model, leading to the derivation of new asymmetric distributions. We also present four real-world applications comparing these new models with the well-known Beta and Kumaraswamy models and several recent unit models.

The remainder of this paper is organized as follows: in Section \ref{sec_main_0}, we propose a symmetric unit-Gumbel (UG) distribution based on the ratio of two correlated Gumbel random variables and study its statistical properties, showing that, despite having only two parameters, its density can be unimodal, U-shaped, W-shaped or M-shaped. In Section \ref{sec_main}, we introduce the skewed unit-Gumbel distribution through a weighting transformation of the UG density. In Section \ref{Power-transformed unit-Gumbel distribution}, we introduce the extended unit-Gumbel distribution based on a power transformation of the stochastic representation of the UG model. In Section~\ref{sec:tug}, we derive an exponentially tilted version of the UG distribution from a weighting scheme based on the quotient of a truncated exponential kernel density and the moment-generating function of the UG distribution. In Section \ref{sec:BUG}, we extend the UG family via a size-biased construction, while in Section \ref{Bimodal} we introduce two bimodal extensions of the UG model. In Section \ref{sec:moments}, we compare the PDFs of the proposed models and study their moments. Section \ref{sec:app} presents applications to real datasets. Tables reporting model selection criteria and distance measures, along with diagnostic plots, are provided in Appendix \ref{ap1}.

 \section{The symmetric unit-Gumbel distribution} \label{sec_main_0}

In this section, we propose a symmetric UG distribution on the unit interval. The model is parameterized by a scale parameter and a dependence parameter, and is obtained through a transformation linking the unit interval to an extreme-value structure. This formulation provides a flexible baseline distribution for modeling data supported on $(0,1)$.

 \begin{definition}
     	We say that a continuous random variable $W$, with support $(0, 1)$, follows a symmetric unit-extreme Gumbel (UG) distribution with parameters $\sigma > 0$ and $0\leqslant \rho\leqslant 1$, denoted by $W\sim {\rm UG}(\sigma,\rho)$, if its PDF is given by
\begin{align}\label{pdf-main}
	f_W(w)
	=
\frac{{(x^\sigma+1)^2\Big\{}2\rho(x+1)^{-3}\left[1-\rho(x+1)^{-1}+x^{-1}\right]
	-
	\left[1-\rho(x+1)^{-2}\right]\left[\rho(x+1)^{-2}-x^{-2}\right]{\Big\}}}
{\sigma x^{\sigma-1}\left[1-\rho(x+1)^{-1}+x^{-1}\right]^2},
\end{align}
where
\begin{align}\label{def-x}
	x
	\equiv
	\left(\frac{w}{1-w}\right)^{1/\sigma}, \quad 
	0<w<1.
\end{align}
 \end{definition}

The corresponding CDF of $W$ is given by
\begin{align}\label{CDF}
	F_W(w)
	= \left\{\begin{array}{cc}
	    0 & w\leqslant 0, 
        \\[0,2cm]
	    \frac{1-\rho\left[\left({\frac{w}{1-w}}\right)^{1/\sigma}+1\right]^{-2}}{1-\rho\left[\left({\frac{w}{1-w}}\right)^{1/\sigma}+1\right]^{-1}+\left[\left({\frac{w}{1-w}}\right)^{1/\sigma}\right]^{-1}}, & 0<w<1,
        \\[0,6cm]
        1,& w\geqslant 1.
	\end{array}\right.
\end{align}
{Equivalently, multiplying numerator and denominator by $x(x+1)^2$, with $x$ as in \eqref{def-x},
\begin{align}\label{CDF-rational}
F_W(w)=\frac{x\left[(x+1)^2-\rho\right]}{(x+1)\left[(x+1)^2-\rho x\right]},\quad 0<w<1.
\end{align}
}

\begin{remark}\label{rem-explicit-cdf}
	Taking $\rho=0$ in \eqref{CDF}, we get (for $0 < w < 1$)
\begin{align*}
		F_W(w)
		=
		\dfrac{w^{1/\sigma}}{w^{1/\sigma}+(1-w)^{1/\sigma}}.
	\end{align*}
\end{remark}

\begin{remark}
The CDF and the PDF of the UG model admit a simpler form. Denote
\begin{align}\label{def-t-q}
t\equiv\frac{x}{1+x}=\frac{w^{1/\sigma}}{w^{1/\sigma}+(1-w)^{1/\sigma}}
\quad\text{and}\quad
q\equiv t(1-t),
\quad 0<w<1,
\end{align}
with $x$ as in \eqref{def-x}. The CDF \eqref{CDF-rational} can be written as
\begin{align}\label{CDF-t}
F_W(w)=\frac{t\left[1-\rho(1-t)^2\right]}{1-\rho q}
=t+\frac{\rho\,q\,(2t-1)}{1-\rho q},
\quad 0<w<1.
\end{align}
The chain rule gives the following PDF, which is equivalent to \eqref{pdf-main}:
\begin{align}\label{pdf-t}
f_W(w)=\frac{q\left(1-\rho+4\rho q-\rho^2q^2\right)}{\sigma\, w(1-w)(1-\rho q)^2},
\quad 0<w<1.
\end{align}
Since $t$ is the CDF of the UG model with $\rho=0$ (see Remark~\ref{rem-explicit-cdf}), \eqref{CDF-t} displays the UG distribution as a perturbation of the case $\rho=0$.     
\end{remark}

\subsection{Symmetry, behavior near the boundaries and shapes}\label{rem-1}
	Note that, for $0<w<1$,
	\begin{align*}
		1-
F_W(1-w)
&=
1-
\frac{1-\rho\left(x^{-1}+1\right)^{-2}}{1-\rho\left(x^{-1}+1\right)^{-1}+{x}}
\\[0,2cm]
&{=
1-\frac{(x+1)^2-\rho x^2}{(x+1)\left[(x+1)^2-\rho x\right]}
=
\frac{x\left[(x+1)^2-\rho\right]}{(x+1)\left[(x+1)^2-\rho x\right]}
\stackrel{\eqref{CDF-rational}}{=}}
F_W(w),
	\end{align*}
	where $x$ is as given in \eqref{def-x}. Note that replacing $w$ by $1-w$ in \eqref{def-x} replaces $x$ by $x^{-1}$.
    
Alternatively, since $\sigma_1=\sigma_2=\sigma$, the CDF \eqref{id-000} is symmetric in $(x_1,x_2)$, that means,  $(X_1,X_2)^\top\stackrel{d}{=}(X_2,X_1)^\top$ and hence $X_1-X_2\stackrel{d}{=}X_2-X_1$.

From \eqref{def-t-q}, $t\sim w^{1/\sigma}$ and $q\sim w^{1/\sigma}$ as $w\downarrow 0$. Hence, by \eqref{CDF-t} and \eqref{pdf-t}, as $w\downarrow 0$,
\begin{align*}
&F_W(w)\sim(1-\rho)\,w^{1/\sigma}
\quad\text{and}\quad
f_W(w)\sim\frac{1-\rho}{\sigma}\,w^{1/\sigma-1},
\quad\text{if } 0\leqslant\rho<1,
\\[0,1cm]
&F_W(w)\sim 2\,w^{2/\sigma}
\quad\text{and}\quad
f_W(w)\sim\frac{4}{\sigma}\,w^{2/\sigma-1},
\quad\text{if } \rho=1,
\end{align*}
and, by the symmetry about $w=1/2$, the same behavior holds as $w\uparrow 1$ with $w$ replaced by $1-w$.

Consequently, {for $0\leqslant\rho<1$,} $f_W(0^+)=f_W(1^-)=0$ if $\sigma<1$. These limits are finite and positive if $\sigma=1$ and $f_W$ is unbounded at both endpoints if $\sigma>1$. 
{For $\rho=1$, the threshold $\sigma=1$ is replaced by $\sigma=2$: $f_W(0^+)=f_W(1^-)=0$ if $\sigma<2$, $f_W(0^+)=f_W(1^-)=2$ if $\sigma=2$, and $f_W$ is unbounded at both endpoints if $\sigma>2$.}
 Thus, the UG density is not always unimodal. For $\rho=0$, it is unimodal if $\sigma<1$, uniform if $\sigma=1$ (Remark~\ref{rem-explicit-cdf}) and U-shaped if $\sigma>1$.

\subsection{The UG model arising as a ratio of transformed correlated Gumbel variables}

In this part, we show that the UG random variable $W$ in \eqref{pdf-main} can be interpreted as a correlated ratio of form
$
\exp\{X_1\}/(\exp\{X_1\}+\exp\{X_2\}),
$
where the vector $(X_1, X_2)^\top$ follows a bivariate extreme distribution with 
Gumbel margins, as described in \cite[][p.~7, Item~6]{Elshamy1992}.

Indeed, according to \cite{Elshamy1992}, a random vector 
$(X_1, X_2)^\top \sim \text{BEG}(\sigma_1,\sigma_2,\rho)$, with $\sigma_1=\sigma_2=\sigma$, 
has a bivariate extreme distribution whenever its CDF is given by \eqref{id-000}, that is,
     \begin{align}\label{id-000}
     	F_{X_1,X_2}(x_1,x_2)
     	=
     	\exp\left\{
     	-\exp\left\{-\frac{x_1}{\sigma}\right\}-\exp\left\{-{\frac{x_2}{\sigma}}\right\}
     	+
     	\rho 
     	\left[\exp\left\{{\frac{x_1}{\sigma}}\right\}+\exp\left\{{\frac{x_2}{\sigma}}\right\}\right]^{-1}
     	\right\},
     \end{align}
 for $x_1, x_2 \in \mathbb{R}$, $\sigma> 0$ and $0 \leqslant \rho \leqslant 1$.

 \begin{remark}
     Location parameters are omitted in \eqref{id-000} because all the constructions below depend on $(X_1,X_2)^\top$ only through the difference $X_2-X_1$. A common location parameter cancels out, whereas different locations $\mu_1\neq\mu_2$ only shift $X_2-X_1$ by $\mu_2-\mu_1$.
 \end{remark}

By using the ratio
 \begin{align*}
	{\frac{\exp\{X_1\}}{\exp\{X_1\}+\exp\{X_2\}}},
\end{align*}
where $(X_1, X_2)^\top \sim \text{BEG}(\sigma,\sigma,\rho)$,
its respective CDF is given by
  \begin{align}\label{id-1}
 	F_{{\frac{\exp\{X_1\}}{\exp\{X_1\}+\exp\{X_2\}}}}(w)
 	=
 	F_{X_1-X_2}(\text{logit}(w)),
    \quad 0<w<1,
 \end{align}
 where
$
 \text{logit}(w)=\log\left({w/(1-w)}\right)
$
 is the logit function.
 
Moreover, for $z\in\mathbb{R}$,
 \begin{align}\label{cdf-diference}
 	F_{X_1-X_2}(z)
 	&=
 	\int_{-\infty}^{\infty} F_{X_1}(x_2+z\vert X_2=x_2) f_{X_2}(x_2)  {\rm d}x_2
 	\nonumber
 	\\[0,2cm]
 	&=
 	\int_{-\infty}^{\infty} 
 	F_{Z_1}\left(z_2+{\frac{z}{\sigma}}\bigg\vert Z_2=z_2\right) f_{Z_2}\left(z_2\right)  {\rm d}z_2,
 	\quad 
 	(Z_1, Z_2)^\top\sim\text{BEG}(1,1,\rho),
 \end{align}
where, in the last step, we used the change of variable $z_2 = x_2/\sigma$. 
 
Because
\begin{align*}
	 	F_{Z_1}(z_1\vert Z_2=z_2)
	 	=
	 	{1\over f_{Z_2}(z_2)}
	 	\int_{-\infty}^{z_1}
	 	f_{Z_1,Z_2}(s,z_2)
	 	{\rm d}s
	 	&=
	 {1\over f_{Z_2}(z_2)} \, 
	 	{\partial\over \partial z_2}
	 \int_{-\infty}^{z_1}
	 {\partial\over \partial s}
	 F_{Z_1,Z_2}(s,z_2)
	 {\rm d}s
	 \\[0,2cm]
	 &=
	 	 {1\over f_{Z_2}(z_2)} \, 
	 {\partial\over \partial z_2}  \,
	 F_{Z_1,Z_2}(z_1,z_2),
\end{align*} 
the integral in \eqref{cdf-diference} takes the form
\begin{align}\label{cdf-diferenc-1}
	\int_{-\infty}^{\infty} 
{\partial\over \partial z_2} 
F_{Z_1,Z_2}(z_1,z_2)
\Bigg\vert_{z_1=z_2+{\frac{z}{\sigma}}}
{\rm d}z_2.
\end{align}

As
\begin{align*}
	 {\partial\over \partial z_2} 
F_{Z_1,Z_2}(z_1,z_2)
&=
\left\{
\exp\left\{-z_2\right\}
-
\rho 
\left[\exp\left\{z_1\right\}+\exp\left\{z_2\right\}\right]^{-2}
\exp\left\{z_2\right\}
\right\}
\\[0,2cm]
&\times 
	\exp\left\{
-\exp\left\{-z_2\right\}
+
\rho 
\left[\exp\left\{z_1\right\}+\exp\left\{z_2\right\}\right]^{-1}
\right\}
\exp\left\{
-\exp\left\{-z_1\right\}
\right\},
\end{align*}
the integral in \eqref{cdf-diferenc-1} becomes
\begin{align*}
	&= 	
	\left[
	1
-
	\rho 
	\left(\exp\left\{{\frac{z}{\sigma}}\right\}+1\right)^{-2}
	\right]
	\int_{-\infty}^{\infty} 
	\exp\left\{-z_2
	-
	\left[
	1
	-
	\rho 
	\left(\exp\left\{{\frac{z}{\sigma}}\right\}+1\right)^{-1}
	+
	\exp\left\{-{\frac{z}{\sigma}}\right\}
	\right]
	\exp\left\{-z_2\right\}
	\right\}
	{\rm d}z_2
	\\[0,2cm]
	&=
	{
		1
-
		\rho 
		\left(\exp\left\{{\frac{z}{\sigma}}\right\}+1\right)^{-2}
		\over 	
		1
		-
		\rho 
		\left(\exp\left\{{\frac{z}{\sigma}}\right\}+1\right)^{-1}
		+
		\exp\left\{-{\frac{z}{\sigma}}\right\}
	},
\end{align*}
provided
\begin{align}\label{condition}
	1
-
\rho 
\left(\exp\left\{{\frac{z}{\sigma}}\right\}+1\right)^{-1}
+
\exp\left\{-{\frac{z}{\sigma}}\right\}>0.
\end{align}

Hence, we have proven that
\begin{align}\label{cdf-difference}
	 	F_{X_1-X_2}(z)
	 	=
	 	{
	 	1
-
	 	\rho 
	 	\left(\exp\left\{{\frac{z}{\sigma}}\right\}+1\right)^{-2}
	 	\over 	
	 	1
	 	-
	 	\rho 
	 	\left(\exp\left\{{\frac{z}{\sigma}}\right\}+1\right)^{-1}
	 	+
	 	\exp\left\{-{\frac{z}{\sigma}}\right\}
	 },
	 \quad 
	 z\in\mathbb{R},
\end{align}
whenever the condition \eqref{condition} be satisfied. {Since $0\leqslant\rho\leqslant 1$ and $(\exp\{z/\sigma\}+1)^{-1}<1$, condition \eqref{condition} holds for every $z\in\mathbb{R}$, which implies that \eqref{cdf-difference} is valid on the whole real line.}

Combining \eqref{id-1} and \eqref{cdf-difference}, we obtain
\begin{align}\label{id-5}
F_{{\frac{\exp\{X_1\}}{\exp\{X_1\}+\exp\{X_2\}}}}(w)
=
	{
	1
-
	\rho 
	\left(\exp\left\{{\frac{z}{\sigma}}\right\}+1\right)^{-2}
	\over 	
	1
	-
	\rho 
	\left(\exp\left\{{\frac{z}{\sigma}}\right\}+1\right)^{-1}
	+
	\exp\left\{-{\frac{z}{\sigma}}\right\}
}
		=
F_W(w),
\quad
z=\log\left({\frac{w}{1-w}}\right).
\end{align}

That is,
\begin{align}\label{id-1-1}
	W\stackrel{d}{=}{\frac{\exp\{X_1\}}{\exp\{X_1\}+\exp\{X_2\}}}.
\end{align}
Hence, in distribution, the UG random variable {$W$} may be interpreted as the {ratio} in \eqref{id-1-1}, where $X_1$ and $X_2$ follow the bivariate extreme-value distribution in \eqref{id-000} for $(X_1,X_2)^\top$
\citep{Elshamy1992}.

\begin{remark}
When $\rho = 0$, the random variables $X_1$ and $X_2$ are independent, with
$X_1 \sim \mathrm{Gumbel}(0,\sigma)$ and $X_2 \sim \mathrm{Gumbel}(0,\sigma)$.
As a result, $X_2 - X_1\sim\mathrm{Logistic}(0,\sigma)$. Hence, by \eqref{id-1-1}, we obtain
\[
W \stackrel{d}{=} \frac{1}{1+\exp\{L\}},
\quad
L \sim \mathrm{Logistic}(0,\sigma).
\]

\end{remark}

\begin{remark}\label{rem:UF}
If $X\sim\mathrm{Gumbel}(0,\sigma)$, then $\exp\{X\}$ follows a Fr\'echet model with unit scale and shape $1/\sigma$. Hence the ratio \eqref{id-1-1} can be written as $W=Y_1/(Y_1+Y_2)$, where $Y_i=\exp\{X_i\}$, $i=1,2$, follow the bivariate extreme-value distribution with Fr\'echet margins considered by \cite{Vila2025novel}, with equal scales and shape $1/\sigma$. Consequently, $\mathrm{UG}(\sigma,\rho)$ coincides with the unit-Fr\'echet distribution $\mathrm{UF}(1,1/\sigma,\rho)$. In general, The extensions introduced in Sections~\ref{sec_main}--\ref{Bimodal} are not members of the UF family.
\end{remark}

{
 \subsection{Stochastic representation and random sample generator}
 }
 
It follows from \eqref{id-1-1} that
\begin{align}\label{id-1-2}
W \stackrel{d}{=} g(X_2 - X_1),
\quad
g(x) \equiv \frac{1}{1+\exp\{x\}}, \quad x\in\mathbb{R}.
\end{align}

{
Note that the bivariate distribution with Gumbel marginals $F_{X_1,X_2}(x_1,x_2)$ given in \eqref{id-000} is a composition of a copula CDF $C(\cdot, \cdot):[0,1]\times[0,1]\rightarrow[0,1]$ with margins Gumbel CDFs $(F_{X_1}(x_1), F_{X_2}(x_2))$, where $X_1$ and $X_2$ are correlated random variables both with distribution
{Gumbel$(0,\sigma)$}. That is,
$$ F_{X_1,X_2}(x_1,x_2) = C(F_{X_1}(x_1), F_{X_2}(x_2)), ~~x_1,x_2\in\mathbb{R},
\quad 
C(u_1,u_2) = u_1 u_2 \exp\left\{ -\rho \left[ \frac{1}{\log(u_1)} +\frac{1}{\log(u_2)} \right]^{-1} \right\}.
$$

Aiming to simulate a random sample $W_1, \cdots, W_n$ from the UG model, we use {Algorithm \ref{algo:random_sample}, described below,} which simulates {$W = {\exp\{X_1\}}/[{\exp\{X_1\}+\exp\{X_2\}}]$} $\sim f_W(\cdot;\boldsymbol{\theta})$ based on a simulation of $(X_1,X_2)\sim F_{X_1,X_2}$. For a further discussion on this algorithm, we refer the reader to \cite{Mai2017simulating}.

\begin{algorithm}[htb!]
\caption{Computational sampling of the UG distribution}
\label{algo:random_sample}
\begin{algorithmic}[1]
    \Statex \textbf{Input:} $\bm\theta = (\sigma, \rho)^\top \in (0,\infty)\times[0,1]$.
    \Statex \textbf{Output:}  $W\sim f_W(\cdot; \bm\theta)$.

 \State Simulate $U_2 \sim \mathrm{Uniform}[0,1]$.
 %from the uniform distribution.

\State  Compute the partial derivative 
\begin{eqnarray}
    \nonumber F_{U_1 | U_2} (u_1) &:=& \left. \frac{\partial}{\partial u_2} C(u_1, u_2)\right|_{u_2 = U_2}\\
    \nonumber &=& u_1
\exp\!\left\{-\rho\left[\frac{1}{\log(u_1)}+\frac{1}{\log( u_2)}\right]^{-1}\right\}\left[1-\rho\frac{1}{(\log(u_2))^2}\left(\frac{1}{\log(u_1)}+\frac{1}{\log(u_2)}\right)^{-2}\right].
\end{eqnarray}

\State  Compute the generalized inverse $F_{U_1|U_2}^{-1}$ numerically:
$$F_{U_1|U_2}^{-1} (v) := \inf\left\{u_1 > 0; F_{U_1|U_2} (u_1) \geq v\right\},~ v \in (0, 1),$$

\State  Get a sample $V \sim \mathrm{Uniform}[0,1]$, independent of $U_2$.

\State  Define $U_1 := F_{U_1| U_2}^{-1} (V)$ and take $(U_1, U_2)^\top$ as the random vector of the copula $C$.

\State Compute $(X_1,X_2)^\top\sim F_{X_1,X_2}$ as
$$ (X_1, X_2)^\top = (F_{X_1}^{-1}(U_1), F_{X_2}^{-1}(U_2))^\top, $$
where $F_{X_1,X_2}$ is given in \eqref{id-000} and $F_{X_1}$ and $F_{X_2}$ denote the CDFs of Gumbels margins, that is, $$F_{X_i}^{-1}(u)=-\sigma\log(-\log(u)),~~ i=1,2.$$

  \State \textbf{Return} $W=g(X_2-X_1)$, as described in \eqref{id-1-1}.
    
\end{algorithmic}
\end{algorithm}

  \subsection{Quantiles}\label{subsec:quantiles_UG}

The quantile function is central to probability modeling, as it enables random variate generation by transforming a uniform random variable into one following the target distribution.

Since quantiles are {preserved by increasing transformations and reversed ($p\mapsto 1-p$) by decreasing ones, and $g$ in \eqref{id-1-2} is strictly decreasing}, it follows from
\eqref{id-1-2} that the quantile function of $W \sim \mathrm{UG}(\boldsymbol{\theta})$,
denoted by $Q_W(p)$ for $0<p<1$, can be written as
\begin{align}\label{quantile-W}
Q_W(p) = g\!\left(Q_{X_2-X_1}({1-p})\right),
\end{align}
where $g$ is defined in \eqref{id-1-2}, $Q_{X_2-X_1}(p)$ denotes the quantile of
$X_2 - X_1$, and $(X_1, X_2)^\top \sim \mathrm{BEG}(\sigma,\sigma,\rho)$.

To evaluate $Q_{X_2-X_1}(p)$, one may invert the relation
$
F_{X_2-X_1}\!\left(Q_{X_2-X_1}(p)\right) = p,
$
with $F_{X_2-X_1}(z) = 1 - F_{X_1-X_2}(-z)$, where $F_{X_1-X_2}(z)$ is given in
\eqref{cdf-difference}. This representation shows that the quantile function of
the UG distribution can be obtained directly from that of $X_2 - X_1$, thereby
facilitating simulation and numerical evaluation.
{Note also that, by exchangeability, $F_{X_2-X_1}=F_{X_1-X_2}$. Moreover, from \eqref{CDF-rational}, $$Q_W(p)=\frac{x_p^\sigma}{1+x_p^\sigma},$$
where $x_p$ is the unique positive root of the cubic equation
$$(1-p)x^3+(2-3p+\rho p)x^2+(1-\rho-3p+\rho p)x-p=0,$$
which provides a closed-form (Cardano) or very fast numerical evaluation of the UG quantile. For instance, $p=1/2$ gives $x_p=1$ and $Q_W(1/2)=1/2$.}

 \section{The skewed unit-Gumbel distribution} \label{sec_main}

In this section, we introduce the skewed unit-Gumbel (SUG) distribution, defined through a weighting mechanism applied to the UG density.

 \begin{definition}
Let $T$ be a continuous random variable with support $(0,1)$. We say that
 $T$ follows a skewed unit-Gumbel (SUG) distribution with parameter vector
 $\boldsymbol{\theta} = (\sigma,\rho,\alpha)^\top$, where $\sigma>0$,
 $0 \leqslant \rho \leqslant 1$, and $\alpha>0$, denoted by $T\sim{\rm SUG}(\boldsymbol{\theta})$,
 if its PDF takes the form
 \begin{align}\label{main pdf}
 	f_T(t;\boldsymbol{\theta})
 	=
 	\frac{1}{Z_{\boldsymbol{\theta}}}\,
 	f_W(t)F_W(\alpha t),
 	\quad 0<t<1,
 \end{align}
 in which $W \sim {\rm UG}(\sigma,\rho)$ (see Section \ref{sec_main_0}).
 Here, the parameter $\alpha$ acts as a skewness controller, and
 $Z_{\boldsymbol{\theta}}$ is a normalizing constant that ensures the
 density integrates to one, namely
 \begin{align*}
 	Z_{\boldsymbol{\theta}}
 	=
 	\int_0^1
 	f_W(x)\,F_W(\alpha x)\,{\rm d}x .
 \end{align*}
  \end{definition}

 The CDF associated with $T$ then follows
 directly from the definition above and can be written as
 \begin{align}\label{cdf-T}
 	F_T(t;\boldsymbol{\theta})
 	=
 	\frac{1}{Z_{\boldsymbol{\theta}}}
 	\int_0^t 
 	f_W(x)F_W(\alpha x)\,{\rm d}x,
 	\quad 0<t<1.
 \end{align}
 
 This construction shows that the SUG distribution extends the  unit-Gumbel model by introducing an additional parameter that controls asymmetry, while still preserving a tractable analytical form.
 
 \begin{remark}
     The UG model is obtained a limiting case, since $F_W(\alpha t)=1$ for $t\geqslant 1/\alpha$. We have that, for $t\geqslant 1/\alpha$,
     $$f_T(t;\boldsymbol{\theta})\to f_W(t)~~\text{as}~\alpha\to\infty.$$
 \end{remark}

\subsection{The SUG model arising as a truncated ratio}
In this subsection, we highlight a key feature of the skewed unit-Gumbel model.  Specifically, we show that this model arises from a truncated ratio of transformations of correlated random variables.

Indeed, by considering the truncated random variable 
\begin{align*}
	W\vert \{\alpha W>W_0\},
\end{align*}
where {$W\sim {\rm UG}(\sigma,\rho)$} (see Section \ref{sec_main_0}), $W_0$ and $W$ are independent with the same distribution and $\alpha>0$ is the skewness parameter.
Simple calculus shows that, for $0<t<1$,
\begin{align}\label{id-2}
	F_{W\vert \{\alpha W>W_0\}}(t;\boldsymbol{\theta})
	=
	{\int_0^t 
		\frac{\mathbb{P}(W_0\leqslant \alpha x){\rm d}F_{W}(x)}{ 
		\int_0^1
		\mathbb{P}(W_0\leqslant  \alpha x){\rm d}F_{W}(x)}
	}
	=
	{\frac{\int_0^t 
		F_W( \alpha x){\rm d}F_{W}(x)} 
		{\int_0^1 
		F_W( \alpha x){\rm d}F_{W}(x)}
	}
	\stackrel{\eqref{cdf-T}}{=}
	F_T(t;\boldsymbol{\theta}).
\end{align}
Hence, by \eqref{id-1-1} and \eqref{id-2},
\begin{align}\label{rep-est-1}
T\stackrel{d}{=}
W\vert \{\alpha W>W_0\}
\stackrel{d}{=}
{\frac{\exp\{X_1\}}{\exp\{X_1\}+\exp\{X_2\}}}
\Bigg\vert 
\left\{\alpha \,  {\frac{\exp\{X_1\}}{\exp\{X_1\}+\exp\{X_2\}}}>W_0\right\},
\quad 
\alpha>0,
\end{align}
where $W_0$ and the correlated ratio $
\exp\{X_1\}/(\exp\{X_1\}+\exp\{X_2\})
$ are i.i.d, with $(X_1, X_2)^\top \sim \text{BEG}(\sigma,\sigma,\rho)$.

Thus, distributionally, we can view the SUG random variable $T$ as the truncated ratio in \eqref{rep-est-1}, where the variables $X_1$ and $X_2$ come from a bivariate extreme distribution \eqref{id-000} for $(X_1, X_2)^\top$ \citep{Elshamy1992}.

  \subsection{Stochastic representation}

From \eqref{rep-est-1} it follows that
\begin{align}\label{stochastic-rep}
T\stackrel{d}{=}
g(X_2-X_1)\vert \{\alpha g(X_2-X_1)>W_0\}
\stackrel{d}{=}
g(S),
\end{align}
where $g$ is as given in \eqref{id-1-2}, and
\begin{align*}
	S\equiv X_2-X_1 \vert \left\{\alpha g(X_2-X_1)>W_0\right\}.
\end{align*}

Since $W_0$ and $W$ are i.i.d., we have
\[
W_0 \stackrel{d}{=} W \stackrel{d}{=} g(X_2-X_1).
\]
Let $X_0$ be any random variable with $X_0 \stackrel{d}{=} X_2-X_1$ (defined, if necessary, on a product probability space so that it is independent of everything else). Then
\[
g(X_0) \stackrel{d}{=} g(X_2-X_1) \stackrel{d}{=} W_0.
\]
Hence,
\begin{align}\label{def-S}
	S
	=
	X_2-X_1 \vert \left\{\alpha g(X_2-X_1)>g(X_0)\right\},
\end{align}
where $X_0$ and $X_2-X_1$ are i.i.d.

\begin{remark}
Note that the distribution of $S$ can be calculated as follows:
\begin{align}\label{id-2-n}
	F_{S}(s)
	=
	{
	{\int_{-\infty}^s
		\mathbb{P}(g(X_0)\leqslant \alpha g(x)) {\rm d}F_{X_2-X_1}(x)
		\over 
		\int_{-\infty}^{\infty}
	\mathbb{P}(g(X_0)\leqslant \alpha g(x)) {\rm d}F_{X_2-X_1}(x)
	}
	=
	{1\over Z_{\boldsymbol{\theta}}}
	\int_{-\infty}^s
	\kappa_\alpha(x)\,
		{\rm d}F_{X_2-X_1}(x),
	}
\end{align}
{
where $F_{X_1-X_2}$ is as stated in \eqref{cdf-difference}, $\kappa_\alpha(x)\equiv\mathbb{P}(g(X_0)\leqslant \alpha g(x))=F_W(\alpha g(x))$ and $$Z_{\boldsymbol{\theta}}=\int_{-\infty}^{\infty}\kappa_\alpha(x)\,{\rm d}F_{X_2-X_1}(x)=\mathbb{P}(\alpha W>W_0)$$
is the normalizing constant of \eqref{main pdf}. 

Since $g(X_0)\in(0,1)$, we have $\kappa_\alpha(x)=1$ if $\alpha g(x)\geqslant 1$, that is, if $\alpha>1$ and $x\leqslant\log(\alpha-1)$. Otherwise, as $g$ is strictly decreasing, $g(X_0)\leqslant \alpha g(x)$ if and only if $X_0\geqslant g^{-1}(\alpha g(x))$, where
\begin{align*}
	g^{-1}\!\big(\alpha g(x)\big)
	= 
	\log\left(\frac{1+\exp\{x\}-\alpha}{\alpha}\right), \quad 1+\exp\{x\}>\alpha.
\end{align*}
Hence, using $F_{X_2-X_1}(z)=1-F_{X_1-X_2}(-z)$,
\begin{align}\label{kappa}
\kappa_\alpha(x)
=
\begin{cases}
1, & \alpha>1 \ \text{and} \ x\leqslant \log(\alpha-1),
\\[0,1cm]
1-F_{X_2-X_1}\left(g^{-1}(\alpha g(x))\right)
=
F_{X_1-X_2}\left(\log\left(\dfrac{\alpha}{1+\exp\{x\}-\alpha}\right)\right), & \text{otherwise}.
\end{cases}
\end{align}
Finally, since $(X_1,X_2)^\top\stackrel{d}{=}(X_2,X_1)^\top$, we have $F_{X_2-X_1}=F_{X_1-X_2}$, which implies \eqref{id-2-n}.
}
\end{remark}

\subsection{Quantiles}

{Arguing as in Subsection~\ref{subsec:quantiles_UG},} the stochastic
representation in \eqref{stochastic-rep} yields the quantile function of
$T \sim \mathrm{SUG}(\boldsymbol{\theta})$ in the form
\begin{align}\label{stochastic-rep-main}
Q_T(p) = g\left(Q_S({1-p})\right), \quad 0<p<1,
\end{align}
where $g$ is defined in \eqref{id-1-2} and $Q_S(p)$ denotes the quantile function
of $S$ in \eqref{def-S}.

 \section{Power-transformed unit-Gumbel distribution}\label{Power-transformed unit-Gumbel distribution}

In this section, we introduce a power-transformed extension of the UG distribution, termed the extended unit-Gumbel (EUG) distribution, which enhances modeling flexibility on the unit interval.

\begin{definition}
Let $U = W^{1/\alpha}$, where $\alpha > 0$ is a shape parameter and
$W \sim \mathrm{UG}(\sigma,\rho)$ (see Section \ref{sec_main_0}).
We say that a random variable
 $U$ having unitary support follows a power-transformed unit-Gumbel (EUG) distribution with parameter vector
 $\boldsymbol{\theta} = (\sigma,\rho,\alpha)^\top$, where $\sigma>0$,
 $0 \leqslant \rho \leqslant 1$, and $\alpha>0$, denoted by {$U\sim{\rm EUG}(\boldsymbol{\theta})$},
if its PDF is given by
\begin{align}\label{pdf-main-1}
f_U(u;\boldsymbol{\theta})
&=
\frac{{\alpha (y^\sigma+1)^{1+1/\alpha}\Big\{}2\rho
(y+1)^{-3}\left[1-\rho(y+1)^{-1}+y^{-1}\right]
-
\left[1-\rho(y+1)^{-2}\right]\left[\rho(y+1)^{-2}-y^{-2}\right]{\Big\}}}
{\sigma
y^{\sigma/\alpha-1}\left[1-\rho(y+1)^{-1}+y^{-1}\right]^2},
\end{align}
where $\boldsymbol{\theta} = (\sigma,\rho,\alpha)^\top$ is the parameter
vector, with $\sigma>0$, $0 \leqslant \rho \leqslant 1$, and $\alpha>0$, and
\begin{align}\label{def-y}
y
\equiv
\left(\frac{u^\alpha}{1-u^\alpha}\right)^{1/\sigma},
\quad 0<u<1.
\end{align}
\end{definition}

It is clear that the CDF of {$U\sim{\rm EUG}(\boldsymbol{\theta})$} is given by {$F_U(u)=F_W(u^\alpha)$, that is,}
 	\begin{align}\label{CDF-1}
 		F_U(u)
 		=
 		\frac{1-\rho\left[\left({u^\alpha\over 1-u^\alpha}\right)^{1/\sigma}+1\right]^{-2}}{1-\rho\left[\left({u^\alpha\over 1-u^\alpha}\right)^{1/\sigma}+1\right]^{-1}+\left[\left({u^\alpha\over 1-u^\alpha}\right)^{1/\sigma}\right]^{-1}},
 		\quad 
 		0<u<1,
 	\end{align}
 	{and, consequently, $f_U(u;\boldsymbol{\theta})=\alpha u^{\alpha-1}f_W(u^\alpha)$.}

 \subsection{Stochastic representation}
 
Let $U \sim \mathrm{EUG}(\boldsymbol{\theta})$. Using \eqref{id-1-1}, we obtain
\begin{align}\label{id-1-1-new}
U \stackrel{d}{=}
\frac{\exp\{X_1/\alpha\}}{\bigl(\exp\{X_1\}+\exp\{X_2\}\bigr)^{1/\alpha}}
\stackrel{d}{=}
g^{1/\alpha}(X_2-X_1),
\end{align}
where $(X_1, X_2)^\top \sim \mathrm{BEG}(\sigma,\sigma,\rho)$ and $g$ is as given in \eqref{id-1-2}.

 \subsection{Quantiles}

{Arguing as in Subsection~\ref{subsec:quantiles_UG},} from \eqref{id-1-1-new}  the quantile of $U\sim\text{EUG}(\boldsymbol{\theta})$, denoted by $Q_U(p)$, for $0<p<1$, is given by
\begin{align}\label{quantile-U}
    Q_U(p)=g^{1/\alpha}(Q_{X_2-X_1}({1-p}))
    {=\left[Q_W(p)\right]^{1/\alpha}},
\end{align}
where $g$ is as in \eqref{id-1-2}, $Q_{X_2-X_1}(p)$ is the quantile of $X_2-X_1$, and $(X_1, X_2)^\top \sim \text{BEG}(\sigma,\sigma,\rho)$.

\section{Exponentially tilted unit-Gumbel distribution} \label{sec:tug}

In this section, we introduce an exponentially tilted version of the UG distribution. 

\begin{definition}
Let $W \sim {\rm UG}(\sigma,\rho)$ (see Section \ref{sec_main_0}). 
We say that a random variable $V$ follows an exponentially tilted unit-Gumbel (TUG) distribution with parameter vector 
$\boldsymbol{\theta} = (\sigma,\rho,\alpha)^\top$, where $\sigma>0$, 
$0 \leqslant \rho \leqslant 1$, and $\alpha\in\mathbb{R}$, and we denote this by 
$V \sim {\rm TUG}(\boldsymbol{\theta})$, whenever its PDF is
\begin{align}\label{pdf-main-2}
	f_V(v;\boldsymbol{\theta})
	=
	\frac{\exp\{-\alpha v\} f_W(v)}{\mathcal{M}_\alpha},
	\quad 0<v<1,
\end{align}
where $f_W$ denotes the PDF of the unit-Gumbel distribution, given in \eqref{pdf-main}, and $\mathcal{M}_\alpha=\mathcal{M}_W(\alpha)=\mathbb{E}\!\left[\exp\{-\alpha W\}\right]$ denotes the Laplace
transform of $W$. 
\end{definition}

This tilting mechanism reweights the UG density by an exponential factor, while the normalizing term $\mathcal{M}_W(\alpha)$ ensures that the resulting function is a valid density, since $\mathcal{M}_W(\alpha)$ exists for every $\alpha\in\mathbb{R}$ due to the bounded support of $W$. 

Furthermore, the corresponding CDF of $V$ can be written as
\begin{align}\label{CDF-2}
	F_V(v;\boldsymbol{\theta})
	=
	\frac{\mathbb{E}\left[\exp\{-\alpha W\}
		\mathds{1}_{\{W \leqslant v\}}\right]}
	{\mathcal{M}_\alpha},
	\quad 0<v<1.
\end{align}

\subsection{The TUG model arising as a truncated ratio}\label{The TUG model arising as a truncated ratio}

Let $W \sim \mathrm{UG}(\sigma,\rho)$ and let $\mathrm{U} \sim \mathrm{Uniform}(0,1)$
be independent. Define
\begin{align}\label{def-V}
V \equiv
W \Bigg|
\left\{
\mathrm{U} \leqslant \frac{\exp\{-\alpha W\}}{{c_\alpha}}
\right\}.
\end{align}
{where $c_\alpha\equiv\sup_{0<w<1}\exp\{-\alpha w\}=\max\{1,\exp\{-\alpha\}\}$. Note that $0<\exp\{-\alpha w\}/c_\alpha\leqslant 1$ for all $0<w<1$. 
Then $V \sim \mathrm{TUG}(\boldsymbol{\theta})$. 

Indeed, it is simple to show that, for all Borel measurable function $H$,
\begin{align*}
    \mathbb{E}[H(V)]
    =
    {\mathbb{E}\left[H(W)\mathds{1}_{\left\{
\mathrm{U} \leqslant \frac{\exp\{-\alpha W\}}{{c_\alpha}}
\right\}}\right]\over \mathbb{P\left(\mathrm{U} \leqslant \frac{\exp\{-\alpha W\}}{{c_\alpha}}
\right)}
}
&=
{
\int_0^1
H(w)
\mathbb{P}\left(\mathrm{U} \leqslant \frac{\exp\{-\alpha w \}}{{c_\alpha}}
\right)
f_W(w)
{\rm d}w
\over 
\int_0^1
\mathbb{P}\left(\mathrm{U} \leqslant \frac{\exp\{-\alpha w \}}{{c_\alpha}}
\right)
f_W(w)
{\rm d}w
}
\\[0,1cm]
&=
{
{
{1\over c_\alpha}\int_0^1
H(w)
\exp\{-\alpha w \}
f_W(w)
{\rm d}w
\over 
{1\over c_\alpha}\int_0^1
\exp\{-\alpha w \}
f_W(w)
{\rm d}w
}
}
\\[0,1cm]
&=
{1\over \mathcal{M}_\alpha}
\int_0^1
\exp\{-\alpha w \}
H(w)
f_W(w)
{\rm d}w.
\end{align*}
Letting $H(x)=\mathds{1}_{\{x\leqslant v\}}$, we get
\begin{align*}
    F_V(v;\boldsymbol{\theta})
    =
    {1\over \mathcal{M}_\alpha}
\int_0^v
\exp\{-\alpha w \}
f_W(w)
{\rm d}w,
\quad
0<v<1.
\end{align*}
In other words, $V \sim \mathrm{TUG}(\boldsymbol{\theta})$.

\subsection{Stochastic representation}

Using \eqref{id-1-1} and \eqref{def-V}, we obtain the representation
\begin{align}\label{rep-est-1-V}
V
&\stackrel{d}{=}
\frac{\exp\{X_1\}}{\exp\{X_1\}+\exp\{X_2\}}
\Bigg|
\left\{
\mathrm{U} \leqslant
\frac{
\exp\left\{
-\alpha
\frac{\exp\{X_1\}}{\exp\{X_1\}+\exp\{X_2\}}
\right\}
}
{{c_\alpha}}
\right\}
\nonumber
\\[0,2cm]
&\stackrel{d}{=}
g(X_2 - X_1)
\Bigg|
\left\{
\mathrm{U} \leqslant
\frac{
\exp\!\bigl\{
-\alpha\, g(X_2 - X_1)
\bigr\}
}
{{c_\alpha}}
\right\}
\stackrel{d}{=}
g(S),
\end{align}
where $(X_1, X_2)^\top \sim \mathrm{BEG}(\sigma,\sigma,\rho)$,
$g$ is as defined in \eqref{id-1-2}, and
\begin{align}\label{def-S-V}
S \equiv X_2 - X_1
\Bigg|
\left\{
\mathrm{U} \leqslant
\frac{
\exp\!\bigl\{
-\alpha\, g(X_2 - X_1)
\bigr\}
}
{{c_\alpha}}
\right\}.
\end{align}

 \subsection{Quantiles}

{Arguing as in Subsection~\ref{subsec:quantiles_UG}, it follows from \eqref{rep-est-1-V} that}
the quantile function of $V \sim \mathrm{TUG}(\boldsymbol{\theta})$, denoted by
$Q_V(p)$ for $0 < p < 1$, is given by
\begin{align}\label{stochastic-rep-main-V}
Q_V(p) = g\!\left(Q_S({1-p})\right),
\end{align}
where $Q_S(p)$ is the quantile function of $S$ defined in
\eqref{def-S-V}.

\section{Size-biased unit-Gumbel distribution}\label{sec:BUG} 

This section extends the UG family via a size-biased construction.
Specifically, starting from $W \sim \mathrm{UG}(\sigma,\rho)$, we define a new random variable by biasing its distribution through a power function to
emphasize larger values.

\begin{definition}\label{def:BUG}
We say that a random variable $R$ follows a size-biased unit-Gumbel (BUG) distribution with
parameter vector $\boldsymbol{\theta} = (\sigma,\rho,\alpha)^\top$, where
$\sigma>0$, $0 \leqslant \rho \leqslant 1$, and {$\alpha>-1/\sigma$ if $0\leqslant\rho<1$, or $\alpha>-2/\sigma$ if $\rho=1$}.
We denote this by $R \sim {\rm BUG}(\boldsymbol{\theta})$. Formally,
the PDF of $R$ is given by
\begin{align}\label{pdf-main-3}
    f_R(r;\boldsymbol{\theta})
    =
    \frac{r^{\alpha} f_W(r)}{\mu_\alpha},
    \quad 0<r<1,
\end{align}
where $f_W$ denotes the PDF of the unit-Gumbel distribution, given in \eqref{pdf-main}, and
$\mu_\alpha=\mathbb{E}[W^\alpha]$ represents the $\alpha$th real moment of $W$.
\end{definition}

The factor $r^{\alpha}$ captures the size-biasing mechanism, while the
normalizing constant $\mu_\alpha$ guarantees that $f_R$ integrates to one. {The restriction on $\alpha$ is needed because, from \eqref{CDF-rational}, 
$$F_W(w)\sim(1-\rho)\,w^{1/\sigma}~~\text{as}~w\downarrow 0$$
when $\rho<1$, and $F_W(w)\sim 2\,w^{2/\sigma}$ when $\rho=1$. Hence $\mu_\alpha=\mathbb{E}[W^\alpha]<\infty$ if and only if $\alpha>-1/\sigma$ (respectively, $\alpha>-2/\sigma$). For $\alpha\geqslant 0$ the moment always exists.} More discussions on moments of the new models are presented in Section \ref{sec:moments}. 

\begin{remark}
    The behavior of $F_W$ near zero (see Subsection~\ref{rem-1}) yields, as $\alpha\downarrow 0$,
\[
f_T(t;\boldsymbol{\theta})\to\frac{t^{\kappa}f_W(t)}{\mathbb{E}[W^{\kappa}]},
\quad 0<t<1,
\qquad
\kappa=\begin{cases}1/\sigma, & 0\leqslant\rho<1,\\ 2/\sigma, & \rho=1,\end{cases}
\]
 that is, the SUG model \eqref{main pdf} approaches the BUG model with $\alpha=\kappa$.
\end{remark}

The CDF of $R$
admits the representation
\begin{align}\label{CDF-3}
    F_R(r;\boldsymbol{\theta})
    =
    \frac{\mathbb{E}\left[
        W^\alpha \mathds{1}_{\{W\leqslant r\}}
    \right]}
    {\mu_\alpha},
    \quad 0<r<1.
\end{align}
This expression highlights that the BUG distribution is obtained by weighting
the original UG law with $W^\alpha$, thereby increasing or decreasing
the relative contribution of larger values within the support $(0,1)$,
depending on the sign and magnitude of $\alpha$.

\subsection{The BUG model arising as a truncated ratio}

Let $W \sim \mathrm{UG}(\sigma,\rho)$ and let $\mathrm{U} \sim \mathrm{Uniform}(0,1)$
be independent random variables. Define
\[
R \equiv
W |
\left\{
\mathrm{U} \leqslant {W^\alpha}
\right\}{, \quad \alpha\geqslant 0}.
\]
Then $R \sim \mathrm{BUG}(\boldsymbol{\theta})$. {Here, for $\alpha\geqslant0$,  the bound $\sup_{0<w<1}w^\alpha=1$ plays the role of $c_\alpha$ in Subsection \ref{The TUG model arising as a truncated ratio}. dividing by $\mu_\alpha<1$ would not be valid, since $w^\alpha/\mu_\alpha>1$ for $w$ close to $1$. For $\alpha<0$, the weight $w^\alpha$ is unbounded on $(0,1)$, which implies that this acceptance-rejection representation with a uniform variable is not available.} 
We omitted the proof of $R \sim \mathrm{BUG}(\boldsymbol{\theta})$, since it is analogous to that made in Subsection \ref{The TUG model arising as a truncated ratio}.

\subsection{Stochastic representation}

Using
\eqref{id-1-1}, we obtain the representation
\begin{align}\label{rep-est-1-R}
R
&\stackrel{d}{=}
\frac{\exp\{X_1\}}{\exp\{X_1\}+\exp\{X_2\}}
\Bigg|
\left\{
\mathrm{U} \leqslant
\frac{
\exp\{\alpha X_1\}
}{
\bigl(\exp\{X_1\}+\exp\{X_2\}\bigr)^{\alpha}
}
\right\}
\nonumber
\\[0,2cm]
&\stackrel{d}{=}
g(X_2 - X_1)
|
\left\{
\mathrm{U} \leqslant
{g^\alpha(X_2 - X_1)}
\right\}
\stackrel{d}{=}
g(S),
{\quad \alpha\geqslant 0,}
\end{align}
where $(X_1, X_2)^\top \sim \mathrm{BEG}(\sigma,\sigma,\rho)$, $g$ is defined in \eqref{id-1-2}, and
\begin{align}\label{def-S-R}
S \equiv X_2 - X_1
|
\left\{
\mathrm{U} \leqslant
{g^\alpha(X_2 - X_1)}
\right\}, \quad \alpha\geqslant 0.
\end{align}
{For every admissible $\alpha$ (see Definition~\ref{def:BUG}), let $S$ be the random variable with PDF
\begin{align}\label{def-S-R-weighted}
f_S(s)=\frac{g^{\alpha}(s)\,f_{X_2-X_1}(s)}{\mu_\alpha},
\quad s\in\mathbb{R},
\end{align}
which is a proper density because, by \eqref{id-1-2}, $\mathbb{E}[g^{\alpha}(X_2-X_1)]=\mathbb{E}[W^{\alpha}]=\mu_\alpha<\infty$. A change of variables then shows that $R\stackrel{d}{=}g(S)$ for every admissible $\alpha$. When $\alpha\geqslant 0$, \eqref{def-S-R-weighted} is exactly the distribution of $S$ in \eqref{def-S-R}, since $\mathbb{P}(\mathrm{U}\leqslant g^{\alpha}(s))=g^{\alpha}(s)$.
}

 \subsection{Quantiles}

{Arguing as in Subsection~\ref{subsec:quantiles_UG}, it follows from the representation $R\stackrel{d}{=}g(S)$ that}
the quantile function of $R \sim \mathrm{BUG}(\boldsymbol{\theta})$, denoted by
$Q_R(p)$ for $0 < p < 1$, can be expressed as
\begin{align}\label{stochastic-rep-main-R}
Q_R(p) = g\left(Q_S({1-p})\right),
\end{align}
where $Q_S(p)$ is the quantile function of $S$ defined in \eqref{def-S-R} {(for $\alpha\geqslant 0$) or, for every admissible $\alpha$, in \eqref{def-S-R-weighted}}.

 \section{Bimodal unit-Gumbel distribution} \label{Bimodal}

In this section, we introduce a flexible extension of the unit-Gumbel model that is able to accommodate bimodality. After studying its properties, we introduce a power-transformed version of the model to enhance its flexibility in capturing diverse data shapes.

\begin{definition}
Let $B$ be a continuous random variable supported on $(0,1)$. We say that $B$
follows a bimodal unit-Gumbel distribution, denoted by
$\mathrm{Bim\!-\!UG}(\boldsymbol{\theta})$, with parameter vector
$\boldsymbol{\theta} = (\sigma,\rho,\alpha,\delta)^\top$, where
$\sigma>0$, $0 \leqslant \rho \leqslant 1$, $\alpha>0$, and $\delta \in \mathbb{R}$.

The PDF of $B$ is defined by
\begin{equation}\label{pdf-main-4}
f_B(b;\boldsymbol{\theta})
=
\frac{\alpha + (1-\delta b)^2}{\mu_{\alpha,\delta}}\,
f_W(b),
\qquad 0<b<1,
\end{equation}
where $f_W$ is the PDF of the UG distribution in
\eqref{pdf-main}, and
$\mu_{\alpha,\delta}
=
\mathbb{E}\left[\alpha + (1-\delta W)^2\right] =\alpha+1-\delta+\delta^2\,\mathbb{E}[W^2]$
is the normalizing constant. 
This construction preserves the unit support and allows for increased shape flexibility, including bimodality.
\end{definition}

The CDF of $B$ can be expressed as
\begin{align}\label{CDF-4}
    F_B(b;\boldsymbol{\theta})
    =
    \frac{\mathbb{E}\left[
\{\alpha + (1-\delta W)^2\} \mathds{1}_{\{W\leqslant b\}}
    \right]}
    {\mu_{\alpha,\delta}},
    \quad 0<b<1.
\end{align}

\subsection{The Bim-UG model arising as a truncated ratio}

Let $W \sim \mathrm{UG}(\sigma,\rho)$ and let $\mathrm{U} \sim \mathrm{Uniform}(0,1)$
be independent. Define
\[
B \equiv
W \Bigg|
\left\{
\mathrm{U} \leqslant \frac{\alpha + (1-\delta W)^2}{{c_{\alpha,\delta}}}
\right\}.
\]
{where $c_{\alpha,\delta}\equiv\sup_{0<w<1}\{\alpha+(1-\delta w)^2\}=\alpha+\max\{1,(1-\delta)^2\}$. The acceptance probability does not exceed $1$.}
Then $B \sim \mathrm{Bim\!-\!UG}(\boldsymbol{\theta})$. 

The proof that $B \sim \mathrm{Bim\!-\!UG}(\boldsymbol{\theta})$ follows arguments analogous to those in Subsection~\ref{The TUG model arising as a truncated ratio} and is therefore omitted.

\subsection{Stochastic representation}

Using
\eqref{id-1-1}, we obtain the stochastic representation
\begin{align}\label{rep-est-1-bim}
B
&\stackrel{d}{=}
\frac{\exp\{X_1\}}{\exp\{X_1\}+\exp\{X_2\}}
\Bigg|
\left\{
\mathrm{U} \leqslant
\frac{
\alpha+\left(1-\delta \,
\frac{\exp\{X_1\}}{\exp\{X_1\}+\exp\{X_2\}}
\right)^2
}
{{c_{\alpha,\delta}}}
\right\}
\nonumber
\\[0,2cm]
&\stackrel{d}{=}
g(X_2 - X_1)
\Bigg|
\left\{
\mathrm{U} \leqslant
\frac{\alpha + \bigl[1-\delta g(X_2 - X_1)\bigr]^2}{{c_{\alpha,\delta}}}
\right\}
\stackrel{d}{=}
g(S),
\end{align}
where $(X_1, X_2)^\top \sim \mathrm{BEG}(\sigma,\sigma,\rho)$, $g$ is defined in \eqref{id-1-2}, and
\begin{align}\label{def-S-bim}
S \equiv X_2 - X_1
\Bigg|
\left\{
\mathrm{U} \leqslant
\frac{\alpha + \bigl[1-\delta g(X_2 - X_1)\bigr]^2}{{c_{\alpha,\delta}}}
\right\}.
\end{align}

 \subsection{Quantiles}

{Arguing as in Subsection~\ref{subsec:quantiles_UG}, it follows from \eqref{rep-est-1-bim} that}
the quantile function of $B \sim \mathrm{Bim\!-\!UG}(\boldsymbol{\theta})$,
denoted by $Q_B(p)$ for $0 < p < 1$, is given by
\begin{align}\label{stochastic-rep-main-bim}
Q_B(p) = g\left(Q_S({1-p})\right),
\end{align}
where $Q_S(p)$ is the quantile function of $S$ defined in
\eqref{def-S-bim}.

\subsection{Power-transformed Bim-UG model} 

The Bim-UG model cannot place both modes close to the same boundary without also placing appreciable mass near the opposite one, a situation that arises, for instance, with the real-data modelling in Section~\ref{sec:app}. 

We then combine the Bim-UG construction with a power transformation. Define $Y=B^{1/\lambda}$, $\lambda>0$, where $B\sim\mathrm{Bim\!-\!UG}(\sigma,\rho,\alpha,\delta)$.
We call the resulting family the Bim-EUG distribution, whose PDF and CDF are given, respectively, by
\begin{equation}\label{pdf-bimeug}
    f_Y(y;\boldsymbol{\theta})
=
\lambda y^{\lambda-1}\,
\frac{\alpha+(1-\delta y^{\lambda})^2}{\mu_{\alpha,\delta}}\,
f_W(y^{\lambda}), ~~0<y<1,
\end{equation}
and
\begin{equation}
F_V(y;\boldsymbol{\theta})=F_B(y^{\lambda};\sigma,\rho,\alpha,\delta),
\quad 0<y<1,
\end{equation}
where $\boldsymbol{\theta} = (\sigma,\rho,\alpha,\delta, \lambda)^\top$ and $f_W$, $\mu_{\alpha,\delta}$ and $F_B$ are as in \eqref{pdf-main-4} and \eqref{CDF-4}.

 By \eqref{rep-est-1-bim} and \eqref{stochastic-rep-main-bim}, $$Y\stackrel{d}{=}g^{1/\lambda}(S),$$
 with $S$ as in \eqref{def-S-bim}. 
 
 Note that $$\mathbb{E}(Y^r)=\mathbb{E}[g^{r/\lambda}(S)], \quad r>0,$$
 and
$$Q_Y(p)=[Q_B(p)]^{1/\lambda}=g^{1/\lambda}(Q_S(1-p)), \quad 0<p<1.$$
In particular, random samples of $Y$ are obtained by raising those of $B$ to the power $1/\lambda$.

\section{PDF models comparison and moments}\label{sec:moments}
 
In this section, we compare the PDFs of the new unit models proposed herein under a given parameter configuration. We also derive their positive real moments.

Figure \ref{fig:pdf_geral} presents the plot of each new unit-Gumbel model, with fixed parameters $\sigma=\rho=1$, $\alpha=0.1$, and $\delta=\lambda=2$.
It is important to note that the baseline model in this work is the UG model. Despite its simple expressions for the PDF and CDF, {the UG model is symmetric about $1/2$, although not necessarily unimodal (see Subsection~\ref{rem-1}), which} makes it necessary to generate new derived models capable of capturing {asymmetric features} in data. The parameter $\alpha$  becomes a perturbation parameter, i.e., when specified, the UG model can be recovered. {For the Bim-UG model, the UG model is recovered whenever $\delta=0$ (for any $\alpha>0$), since the weight $\alpha+(1-\delta b)^2$ then becomes constant.} 
The main points to be highlighted are:

\begin{itemize}
\item The parameter $\alpha=0.1$ was too small to cause significant distortions in the TUG and BUG models compared to the UG model. This was expected, since these models reduce to UG when $\alpha\downarrow0$.
\item The SUG model would only reduce to UG if we take $\alpha \uparrow \infty$. For small $\alpha$, the distribution is left-skewed and exhibits a smooth decay on the left tail.
\item In contrast, the EUG model showed a very high frequency near zero and a very rapid decay in the right tail. This occurs because the model requires $\alpha \approx 1$ to reduce to UG.
\item Finally, the Bim-UG model exhibits symmetric bimodality for small values of $\alpha$ and $\delta \approx 2$, whereas the Bim-EUG model can generate asymmetric bimodal densities.
\end{itemize}
Figure \ref{fig:ug_shapes} presents the shapes of the UG PDF, whose behavior at the center of the support allows for W-shaped or M-shaped distributions. Given these observations, we have new families of unit models capable of capturing different data characteristics, which will be further explored in the following section for real-world data modeling.

 \begin{figure}[H]
	\centering
	\includegraphics[width=1.0\linewidth]{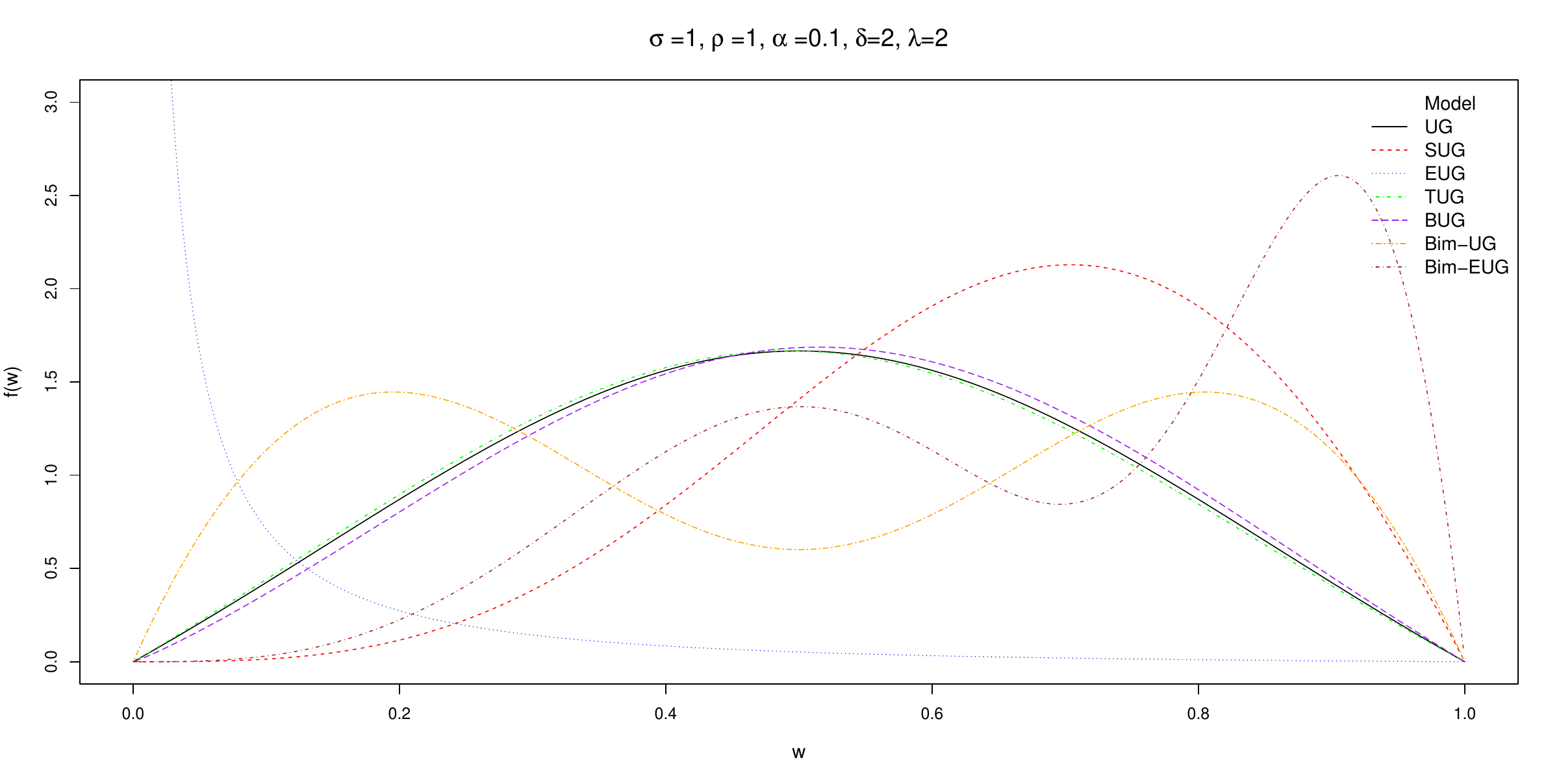}
	\caption{Plot of the new unit-Gumbel PDFs with fixed parameters $\sigma=\rho=1$, $\alpha=0.1$, $\delta=\lambda=2$.}
	\label{fig:pdf_geral}
\end{figure}

 \begin{figure}[H]
	\centering
	\includegraphics[width=1.0\linewidth]{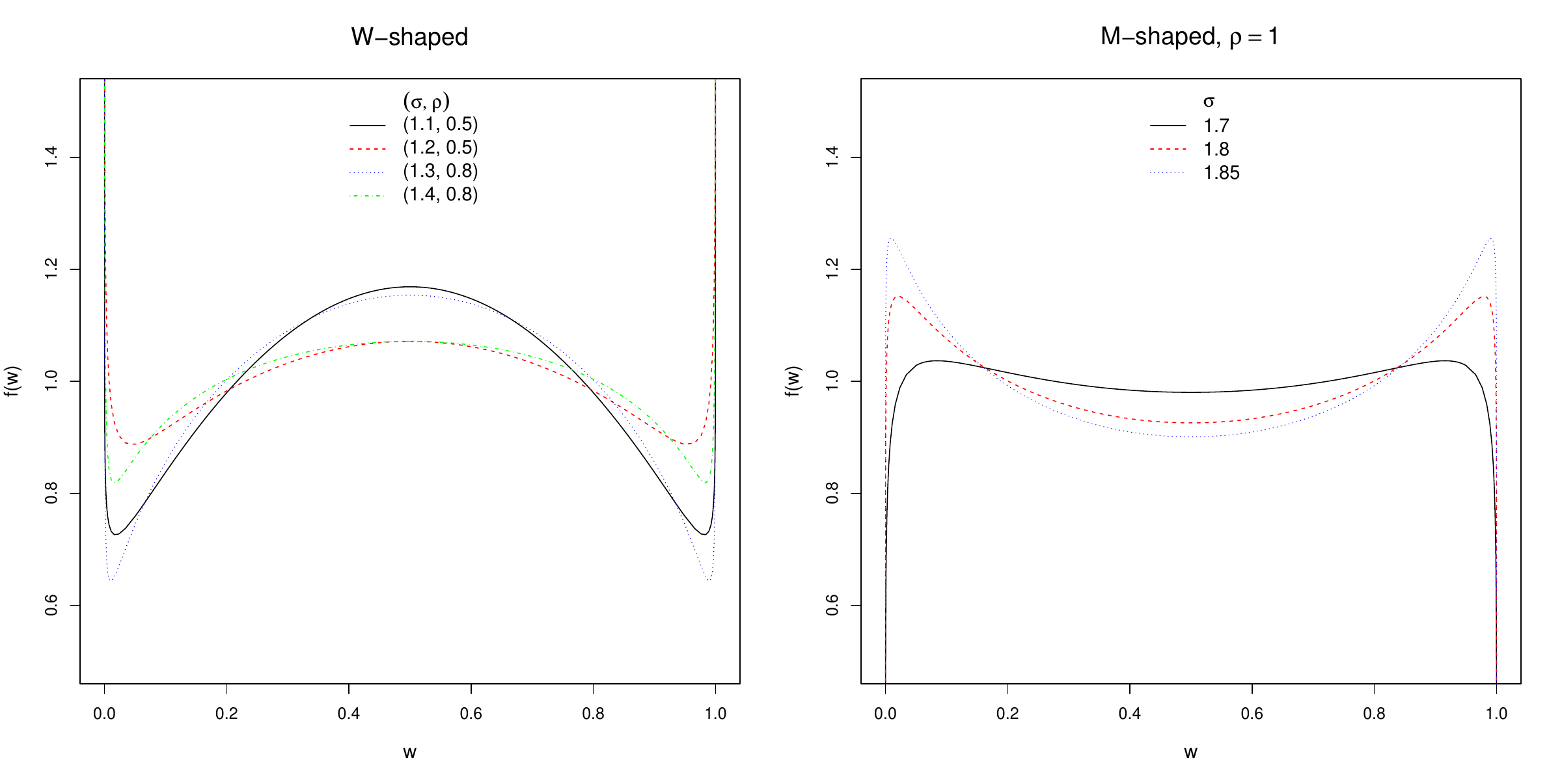}
	\caption{Plots of the UG PDFs with W-shape (left) and M-shape (right).}
	\label{fig:ug_shapes}
\end{figure}

{In general, the} $r$-th moment, $r>0$, of the unit-Gumbel models of Sections \ref{sec_main_0}-\ref{Bimodal} does not admit a closed-form expression {(see Remark~\ref{rem:moments} for exceptions)} and is given by,
$$\mu(r)\equiv r\int_0^1 x^{r-1} [1-F(x)]{\rm d}x,$$
which can be evaluated numerically or expressed as a convergent series. In the above, we slightly simplify the notation by writing $F$ in a universal form for the CDF of all unit-Gumbel models considered in Sections \ref{sec_main_0}–\ref{Bimodal}. 

Since the distributions considered here have bounded support, their {positive} moments and moment-generating functions always exist {(negative moments, such as $\mu_\alpha$ with $\alpha<0$ in the BUG model, may not exist)}, and their existence is therefore not in question.

An expression for the $r$-th moment of the unit-Gumbel models follows by stochastic representations \eqref{id-1-2}, \eqref{stochastic-rep}, \eqref{id-1-1-new},\eqref{rep-est-1-V}, \eqref{rep-est-1-R} and \eqref{rep-est-1-bim}, which is given by
\begin{equation}\label{eq:moments2}
    \mu(r)=\mathbb{E}[g^{r/\xi}(S)]=\int_{-\infty}^{\infty} g^{r/\xi}(s) f_{X_2-X_1\vert A}(s){\rm d}s,
\end{equation}
where {$\xi = \alpha$} in Section \ref{Power-transformed unit-Gumbel distribution}{, since $U^r=g^{r/\alpha}(X_2-X_1)$ by \eqref{id-1-1-new},} and $\xi = 1$ elsewhere. The function $g$ is as given in \eqref{id-1-2}, and $S$ and the event $A$, which depends on $X_2 - X_1$ and is used for conditioning, are defined in each of Sections \ref{sec_main_0}-\ref{Bimodal}. The random variable $X_2 - X_1$ has the CDF derived from Equation \eqref{cdf-difference}.

\begin{remark} Regarding the conditional PDF in \eqref{eq:moments2}, we highlight that:
\begin{enumerate}
    \item for the UG and EUG models there is no conditioning, i.e., $S=X_2-X_1$ and $A$ is the sure event;
    \item for the BUG model, $f_{X_2-X_1\vert A}$ is replaced by the density \eqref{def-S-R-weighted}, which covers every admissible $\alpha$ (including $\alpha<0$).
\end{enumerate}
\end{remark}

The following remark summarizes the positive moments of each unit distribution derived herein. We use the notation introduced in Sections \ref{sec_main_0}--\ref{Bimodal}, namely, $W \sim \operatorname{UG}$, $T \sim \operatorname{SUG}$, $U \sim \operatorname{EUG}$, $V \sim \operatorname{TUG}$, $R \sim \operatorname{BUG}$, $B \sim \operatorname{Bim\text{-}UG}$, and $Y \sim \operatorname{Bim\text{-}EUG}$.

{
\begin{remark}\label{rem:moments}
\begin{itemize}
    \item[(i)] Since $W\stackrel{d}{=}1-W$ (Subsection~\ref{rem-1}), we have $\mathbb{E}[W]=1/2$, all odd central moments of $W$ vanish and ${\rm Var}(W)=\mathbb{E}[W^2]-1/4$. Moreover, $m_r\equiv\mathbb{E}[W^r]=\mathbb{E}[(1-W)^r]=\sum_{i=0}^{r}\binom{r}{i}(-1)^i m_i$, $r\in\mathbb{N}$, so that, for odd $r$,
\[
m_r=\frac{1}{2}\sum_{i=0}^{r-1}\binom{r}{i}(-1)^i m_i;
\]
Moreover, the odd moments of the UG model are determined by its even moments. 

\item[(ii)] For $\rho=0$ and $\sigma=1$, Remark~\ref{rem-explicit-cdf} gives $F_W(w)=w$, that is, $W\sim\mathrm{Uniform}(0,1)$ and $$\mathbb{E}[W^r]={1\over r+1}, \quad r>-1.$$ In this case, all the models of Sections~\ref{sec_main}--\ref{Bimodal} have moments in closed form: for $r>0$,
\begin{eqnarray}
   \nonumber \mathbb{E}[U^r]&=&\frac{\alpha}{\alpha+r},\\[0,2cm]
   \nonumber
    \mathbb{E}[R^r]&=&\frac{\alpha+1}{\alpha+1+r},\\[0,2cm]
    \nonumber
    \mathbb{E}[V^r]&=&\frac{\alpha\,{}_1F_1(r+1;r+2;-\alpha)}{(r+1)\left(1-{\rm e}^{-\alpha}\right)}{\ \ (\alpha\neq 0)},\\\nonumber
    \mathbb{E}[B^r]&=&\frac{(\alpha+1)/(r+1)-2\delta/(r+2)+\delta^2/(r+3)}{\alpha+1-\delta+\delta^2/3},\\[0,2cm]
    \nonumber
    \mathbb{E}[T^r]&=&\left\{\begin{array}{cc}
\frac{2}{r+2},& \text{if } \alpha\leqslant 1,\\[0,2cm]
    \frac{\alpha^{-(r+1)}/(r+2)+\left[1-\alpha^{-(r+1)}\right]/(r+1)}{1-1/(2\alpha)},& \text{if } \alpha>1,
    \end{array}\right.\\[0,2cm]
    \nonumber
 \mathbb{E}[Y^r]&=&\frac{\lambda\left[(\alpha+1)/(r+\lambda)-2\delta/(r+2\lambda)+\delta^2/(r+3\lambda)\right]}{\alpha+1-\delta+\delta^2/3}, ~~ r>-\lambda,
\end{eqnarray}
where ${}_1F_1$ denotes the confluent hypergeometric function. 
\end{itemize}

\end{remark}
}

 		\section{Applications}\label{sec:app}
 		
In order to show the versatility of the new classes of unit distributions derived herein, we fit the models to four datasets with distinct characteristics: unimodal, bimodal and U-shaped. The proposed models perform at least as well as twelve competing models from the literature, highlighting the flexibility and applicability of these new distribution classes.

\subsection{Dataset}
For this study, all analyses were conducted using the R software. First, we consider the rock dataset, which contains measurements of pore shape $(\text{perimeter}/\sqrt{\text{area}})$ from 48 cross-sections of rock samples obtained from a petroleum reservoir. Second, we consider the proportions of Catholics (as opposed to Protestants) in the 47 French-speaking provinces of Switzerland around 1888. Since one province exhibits a proportion of Catholics equal to $100\%$, we adopt the approach proposed by \citep{Smithson2006better} and transform the proportions $y$ into $z=[y(n-1)+1/2]/n$. Third, we consider the Old Faithful dataset, which records the waiting time until the next eruption ($w$) and the eruption duration ($e$), both measured in minutes, for 272 eruptions of the Old Faithful geyser in Yellowstone National Park (USA). We define the variable $z=w/(w+e)$, representing the proportion of the cycle, consisting of an eruption and the subsequent waiting period, that is spent waiting. Finally, we consider the complement of the body fat proportion from the AIS body-fat dataset, which comprises observations from 202 athletes of the Australian Institute of Sport.

The data were imported directly through the software R by the commands:
\begin{verbatim}
data(rock); z1 = rock$shape
data(swiss); y = swiss$Catholic/100; n = length(y); z2 = (y*(n-1) + 0.5)/n
data(faithful); z3 = faithful$waiting/(faithful$waiting + faithful$eruptions)
library(sn); data(ais); z4 = 1-(ais$Bfat/100)
\end{verbatim}

Table~\ref{tab:app_desc} presents descriptive statistics of the four dataset, where CS and CK denote the coefficients of skewness and kurtosis, respectively.

\begin{table}[H]
\centering
\small
\caption{Descriptive statistics for the rock, Catholic proportion, Old Faithful and AIS body-fat datasets}
\label{tab:app_desc}
\begin{tabular}{lrrrrrrrrrr}
\toprule
Data & $n$ & Min & 1st Qu & Median & Mean & 3rd Qu & Max & Sd & CS & CK \\
\midrule
Rock & $48$ & $0.090$ & $0.162$ & $0.199$ & $0.218$ & $0.263$ & $0.464$ & $0.083$ & $1.17$ & $4.11$ \\
Catholic & $47$ & $0.032$ & $0.061$ & $0.159$ & $0.413$ & $0.922$ & $0.989$ & $0.408$ & $0.49$ & $1.39$ \\
Old Faithful & $272$ & $0.937$ & $0.947$ & $0.952$ & $0.954$ & $0.962$ & $0.975$ & $0.009$ & $0.36$ & $2.04$ \\
AIS & $202$ & $0.645$ & $0.819$ & $0.883$ & $0.865$ & $0.915$ & $0.944$ & $0.062$ & $-0.76$ & $2.83$ \\
\bottomrule
\end{tabular}
\end{table}

\subsection{Competing models, numerical procedures and evaluation framework}
In addition to the seven new Gumbel-based unit distributions derived in the previous section, we compare their performance with the benchmark beta and Kumaraswamy models, as well as with the following competing distributions: the unit-Gumbel distribution of Arslan, logit-normal, unit-Gompertz, unit-inverse Gaussian, unit-Weibull, unit-Gumbel type II, Gumbel--logistic unit, unit-Fr\'echet, UBBS, UBBS1, and bimodal beta distributions, all of which were discussed in the Introduction.
% unit-Gumbel distribution of \cite{Arslan2023new}; the beta, Kumaraswamy \citep{Kumaraswamy1980generalized} and logit-normal \citep{Johnson1949systems} distributions; the unit-Gompertz \citep{Mazucheli2019unit}, unit-inverse Gaussian \citep{Ghitany2019unit}, unit-Weibull \citep{Mazucheli2018unit}, unit-Gumbel type II \citep{Shafiq2023flexible}, Gumbel--logistic unit \citep{Stojanovic2024Gumbel} and unit-Fr\'echet \citep{Vila2025novel} distributions; and the bimodal UBBS \citep{MartinezFlorez2024unit}, UBBS1 \citep{Vila24unitbs} and bimodal beta \citep{Vila24bimodalrates} distributions.

We consider a numerical maximization of the log-likelihood of all the twenty models compared, by the quasi-Newton algorithm L-BFGS-B with box constraints (function \texttt{optim}), started from multiple points.
Numerical integrations, when required, were computed using adaptive quadrature via the \texttt{integrate} function. Standard errors can be obtained from the inverse of the observed information matrix, computed by numerical differentiation.

Our analysis compares the seven newly proposed classes of models with the competing models described above. To this end, for each dataset, we present two tables reporting the parameter estimates and model selection criteria (AIC and BIC), as well as several goodness-of-fit measures, including the $L_1$, $L_2$, and supremum distances between the ECDF and the fitted CDF, the distance between the Probability integral transform (PIT) h and the uniform distribution, the Anderson--Darling statistic ($A^2$), and the percentage of quantile residuals falling outside the 95\% envelope (Out).

In the first stage, we rank the models by each information criterion (AIC and BIC) and the Anderson--Darling statistic. The four best-performing models among the twenty candidates are then selected based on their average rank across these criteria. Here, the statistic $A^2$ was included to help exclude models that achieve favorable information criterion values but provide a poor fit to certain regions of the distribution, particularly the tails. In the second stage, the final assessment is complemented by the remaining goodness-of-fit measures and graphical diagnostics, including histograms with fitted PDFs, ECDFs with fitted CDFs, plots of the difference between the ECDF and the fitted CDF, PIT histograms, and normal QQ plots.

To keep the paper concise and emphasize the main findings of the paper, the next subsection focuses on the data analysis and the best-performing models. Complete numerical results and diagnostic plots are provided in the Appendix.

To ensure replicability of our results and provide support for future users of the unit-Gumbel models, all R code is publicly available at \url{https://github.com/...}\footnote{Link will be avaliable at the final version of the paper.}%FSQuintino/unitgumbel.git} (accessed on 20 Dec 2026).

\subsection{Data analysis}

The rock dataset has an unimodal distribution with right skewness. The selected models were TUG, unit-Gompertz, unit-Weibull, and unit-Gumbel type II, with TUG attaining the lowest AIC value (Tables \ref{tab:app_fit_rock} and \ref{tab:app_dist_rock}). Based on the graphical diagnostics (Figures \ref{fig:app_rock_destaques}, \ref{fig:app_rock_pit} and \ref{fig:app_rock_qq}), the unit-Gompertz model was discarded from further comparison. In contrast, TUG remained competitive with the unit-Weibull and unit-Gumbel type II models in both the PIT histograms and the normal QQ plots. Moreover, TUG exhibited comparable performance in terms of the $L_1$, $L_2$, and supremum distances, although the unit-Gumbel type II model achieved the best values for these complementary measures (Table \ref{tab:app_dist_rock}).

\begin{figure}[H]
\centering
\includegraphics[width=1.0\linewidth]{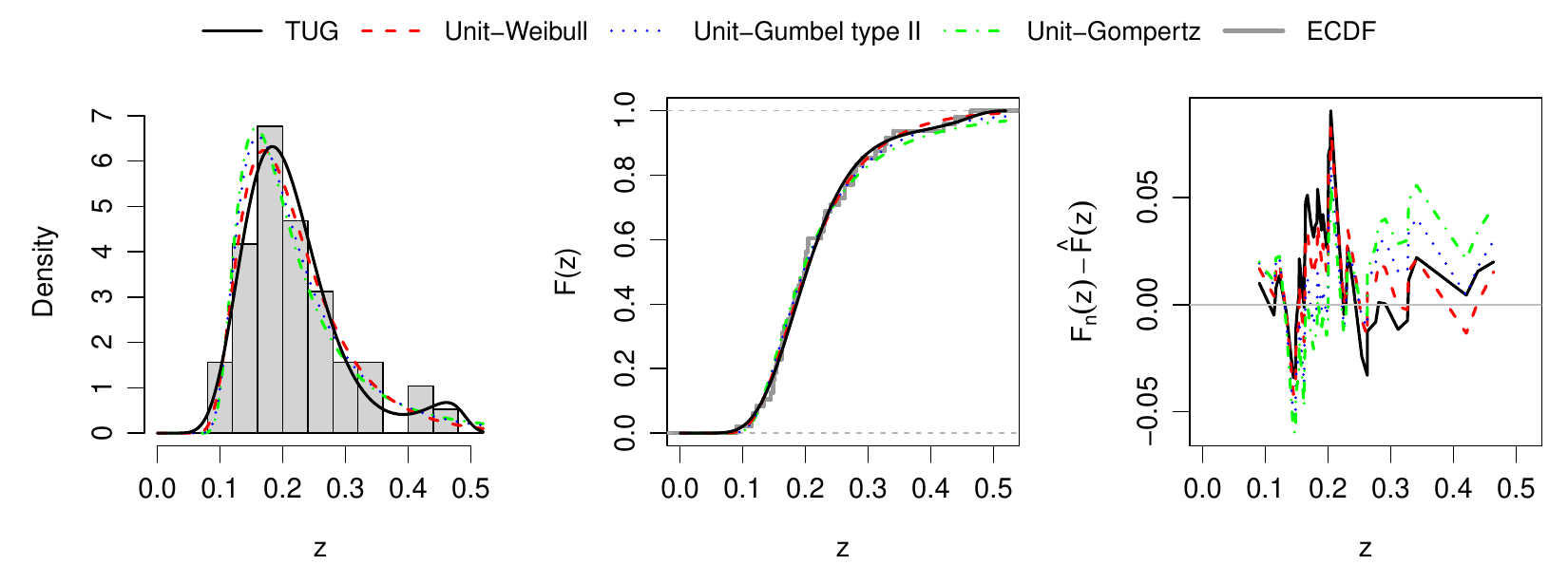}
\caption{Histogram for the rock dataset with the highlighted fitted PDFs (left), ECDF (gray) and fitted CDFs (middle), and difference between the ECDF and the fitted CDF (right)}
\label{fig:app_rock_destaques}
\end{figure}

The Catholic proportion dataset is U-shaped. The selected models are Bim-UG, Bim-EUG, UBBS1, and bimodal beta. Bim-UG appears closer to the ECDF for values up to 0.4, while Bim-EUG and bimodal beta fit better over the remaining interval (Figure \ref{fig:app_swiss_destaques}). UBBS1 has the lowest AIC and BIC, Bim-UG the lowest $L_1$, $L_2$, and Sup distances, and Bim-EUG the lowest PIT distance to uniformity, $A^2$, and percentage outside the envelopes (Tables \ref{tab:app_fit_swiss} and \ref{tab:app_dist_swiss}). Bim-EUG and bimodal beta show better PIT histograms (Figure \ref{fig:app_swiss_pit}). Although the UBBS1 normal QQ plot is nearly parallel to the reference line, it has the highest percentage outside the envelope, while Bim-EUG has the lowest, despite exhibiting an S-shaped pattern (Figure \ref{fig:app_swiss_qq}).

\begin{figure}[H]
\centering
\includegraphics[width=1.0\linewidth]{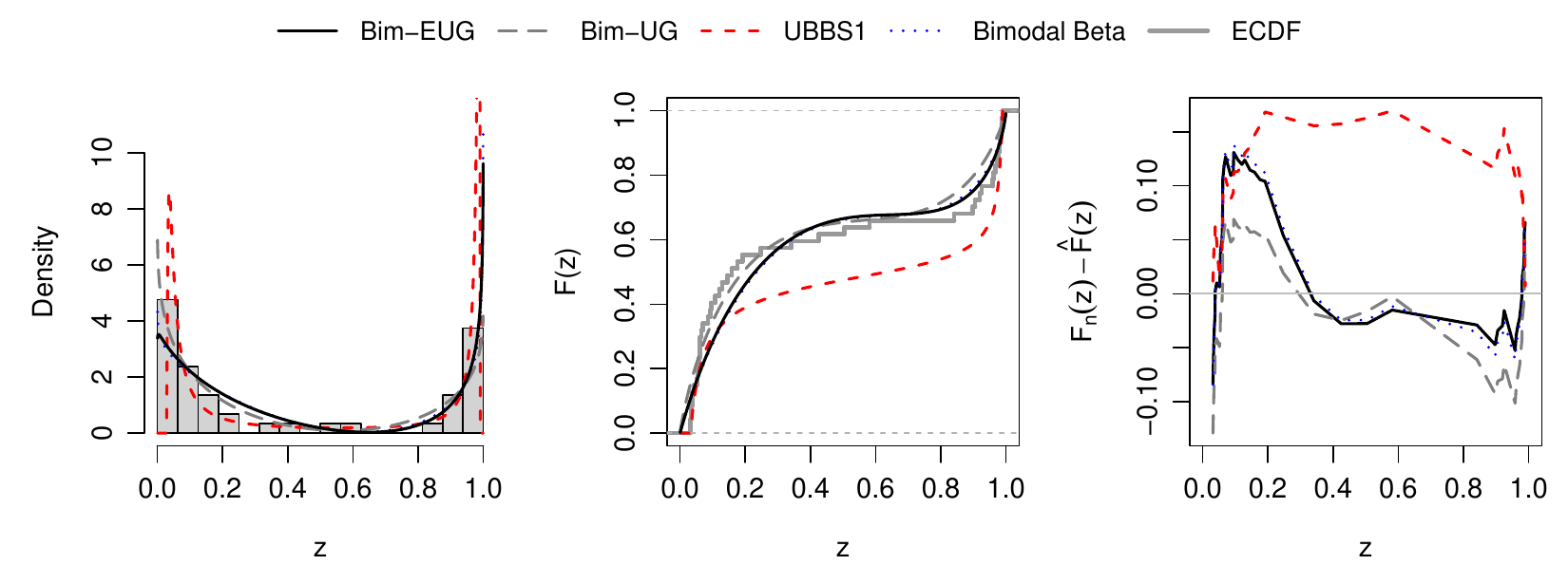}
\caption{Histogram for the Catholic proportion dataset with the fitted highlighted PDFs (left), ECDF (gray) and fitted CDFs (middle), and difference between the ECDF and the fitted CDF (right)}
\label{fig:app_swiss_destaques}
\end{figure}

Although the Old Faithful geyser data exhibit a bimodal distribution, Bim-EUG, bimodal beta, unit-Gumbel type II, and unit-Gompertz were selected based on the information criteria and $A^2$ statistic, even though the last two models fail to capture bimodality (Figure \ref{fig:app_faithful_destaques}). Moreover, Bim-EUG and bimodal beta differ in the depth of the valley between modes: Bim-EUG exhibits a deeper valley, clearly separating the two modes, whereas bimodal beta shows a shallower valley due to its slower decay from the modes. The differences between the ECDF and the fitted CDFs also indicate the superiority of Bim-EUG. The information criteria, complementary metrics, and diagnostic plots further support Bim-EUG as the best-fitting model for these data (Tables \ref{tab:app_fit_faithful} and \ref{tab:app_dist_faithful} and Figures \ref{fig:app_faithful_pit} and \ref{fig:app_faithful_qq}).

\begin{figure}[H]
\centering
\includegraphics[width=1.0\linewidth]{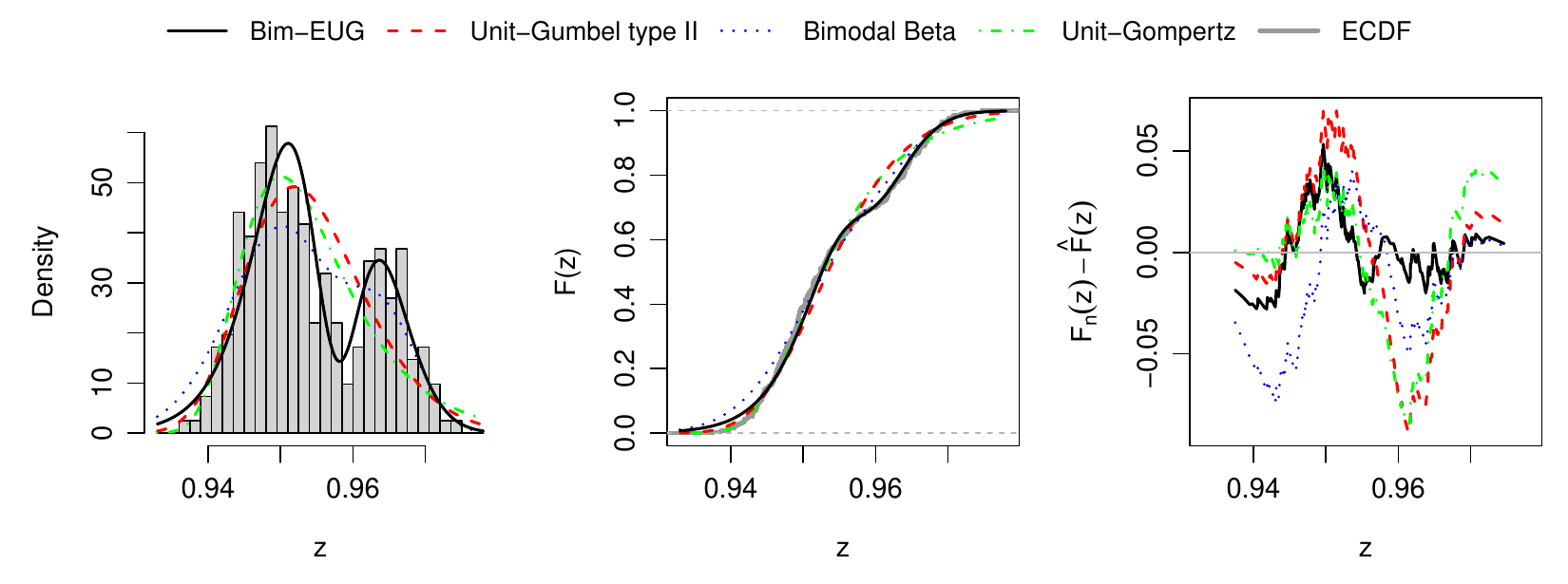}
\caption{Histogram for the Old Faithful dataset with the fitted highlighted PDFs (left), ECDF (gray) and fitted CDFs (middle), and difference between the ECDF and the fitted CDF (right)}
\label{fig:app_faithful_destaques}
\end{figure}

Unlike the previous analysis, all models selected for the AIS body-fat data are genuinely bimodal, as required by the data: Bim-EUG, UBBS, UBBS1, and bimodal beta. Although UBBS and UBBS1 have the lowest AIC and BIC values, they perform worse than Bim-EUG and bimodal beta in the graphical comparisons between the ECDF and fitted CDFs (Figure \ref{fig:app_ais_destaques}). Bimodal beta has the smallest distances, closely followed by Bim-EUG (Tables \ref{tab:app_fit_ais} and \ref{tab:app_dist_ais}). However, the PIT histograms are similar (Figure \ref{fig:app_ais_pit}), while the upper tails of these models fall outside the envelopes (Figure \ref{fig:app_ais_qq}).

\begin{figure}[H]
\centering
\includegraphics[width=1.0\linewidth]{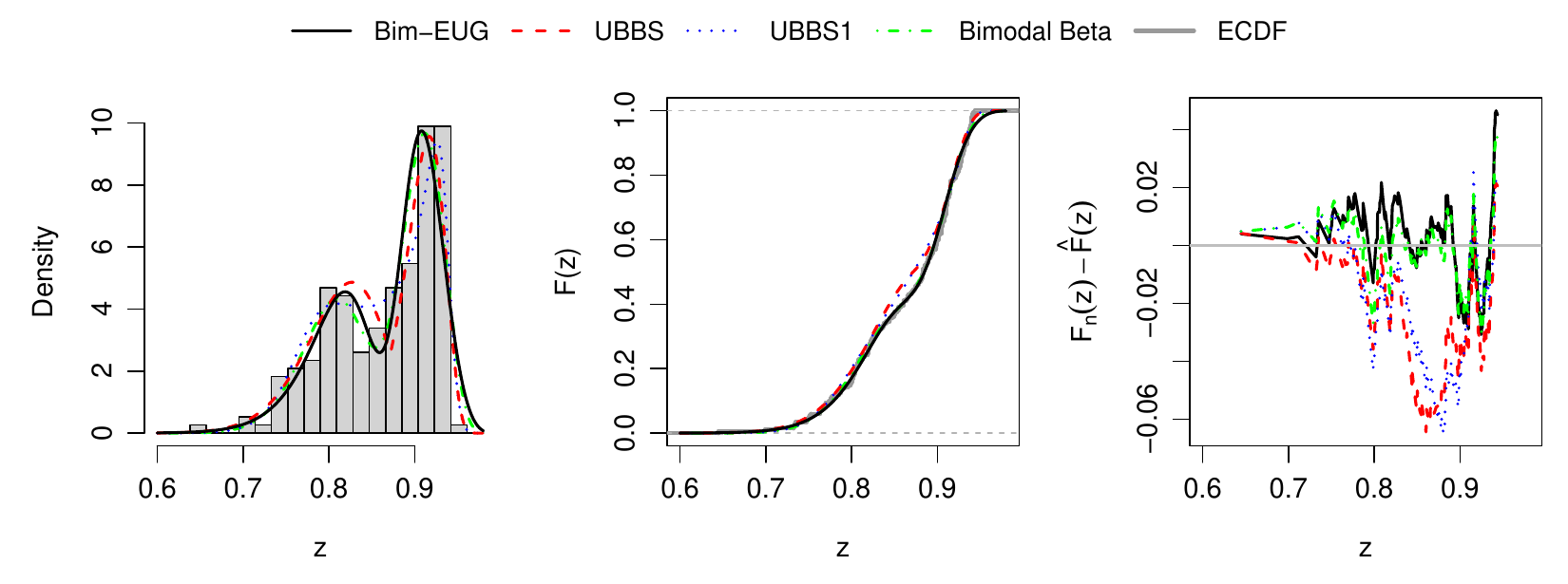}
\caption{Histogram with the fitted highlighted PDFs (left), ECDF (gray) and fitted CDFs (middle), and difference between the ECDF and the fitted CDF (right)}
\label{fig:app_ais_destaques}
\end{figure}

\section{Concluding Remarks}

In this paper, we developed a unified framework for constructing flexible
distributions on the unit interval based on transformed correlated Gumbel variables. By exploiting simple stochastic representations involving ratios and differences of Gumbel random variables, we introduced several extensions that significantly enrich the shape properties of the baseline distribution while retaining analytical and computational tractability.

The proposed models incorporate power transformations, size biasing, truncation, and density tilting, leading to distributions capable of capturing skewness, tail behavior, and bimodality. A key advantage of the framework is that the quantile functions are obtained through monotone transformations of the quantile of a real-valued random variable (and are available in closed form, via a cubic equation, for the UG and EUG models), which facilitates random variate generation and numerical implementation.

Comparing the seven proposed models with thirteen competing models from the literature across four datasets with distinct distributional shapes (unimodal, bimodal, and U-shaped), we selected the four best-performing models for each dataset based on multiple criteria. In all cases, at least one of the proposed models performed as well as or better than the existing alternatives, demonstrating their versatility and practical usefulness. The resulting families provide a flexible toolkit for modeling proportions and rates, complementing existing unit-interval distributions such as the beta and Kumaraswamy models. Future research may further investigate the probabilistic and statistical properties of specific families, as well as extensions to more sophisticated frameworks, including quantile regression, multivariate models, inference under censoring, and additional real-data applications.

 		%\clearpage
 		%
 		\paragraph*{Data availability statement}
 		%{\color{blue}
        The dataset analyzed in Section~\ref{sec:app} are publicly available in the \texttt{R} software.%{\color{red}: \texttt{rock}, \texttt{swiss} and \texttt{faithful} in the \texttt{datasets} package, and \texttt{ais} in the \texttt{sn} package}.}
 		%
 		% \paragraph*{Acknowledgements}
 		% The research was supported in part by CNPq and CAPES grants from the Brazilian government.
 		
 		\paragraph*{Disclosure statement}
 		There are no conflicts of interest to disclose.

        % \paragraph*{Declaration of generative AI and AI-assisted technologies in the manuscript preparation process}
% During the preparation of this work the author(s) used [NAME OF TOOL/SERVICE] to [REASON]. After using this tool/service, the author(s) reviewed and edited the content as needed and take(s) full responsibility for the content of the published article.

\paragraph*{Author Contributions Statement}
All authors contributed equally to the conception and design of the study, data analysis, interpretation of the results, manuscript preparation, and revision. All authors read and approved the final version of the manuscript.

\begin{appendices}
\section{Additional table and figures of the applications}\label{ap1}

This appendix presents, for each dataset analyzed in Section~\ref{sec:app}, the parameter estimates and distance measures tables,  histograms of the PIT values and the normal QQ plots of the quantile residuals for the 20 fitted models.

\begin{table}[H]
\centering
\small
\caption{Parameter estimates and model selection (AIC and BIC) for the rock dataset.}% The four highlighted models are marked with $^\star$.}
\label{tab:app_fit_rock}
\begin{tabular}{llrrr}
\toprule
Model & $\widehat{\bm{\theta}}^\top$ & $\ell(\widehat{\bm{\theta}})$ & AIC & BIC \\
\midrule
UG & $(1.48, 1.00)$ & $1.35$ & $1.31$ & $5.05$ \\
SUG & $(1.61, 1.00, 8.17)$ & $3.26$ & $-0.53$ & $5.08$ \\
EUG & $(0.18, 0.00, 0.44)$ & $56.24$ & $-106.48$ & $-100.87$ \\
TUG$^\star$ & $(0.09, 0.98, 72.84)$ & $59.44$ & $\mathbf{-112.88}$ & $-107.26$ \\
BUG & $(0.65, 1.00, -2.35)$ & $25.13$ & $-44.26$ & $-38.65$ \\
Bim-UG & $(1.03, 1.00, 0.00, 1.48)$ & $40.82$ & $-73.65$ & $-66.16$ \\
Bim-EUG & $(0.20, 0.37, 0.00, 3.02, 0.37)$ & $58.44$ & $-106.89$ & $-97.53$ \\
Unit-Gumbel (Arslan) & $0.49$ & $21.25$ & $-40.49$ & $-38.62$ \\
Beta & $(5.94, 21.21)$ & $55.60$ & $-107.20$ & $-103.46$ \\
Kumaraswamy & $(2.72, 44.66)$ & $52.49$ & $-100.98$ & $-97.24$ \\
Logit-Normal & $(-1.34, 0.46)$ & $56.98$ & $-109.97$ & $-106.23$ \\
Unit-Gompertz$^\star$ & $(0.0053, 2.99)$ & $56.64$ & $-109.29$ & $-105.55$ \\
Unit-Inverse Gaussian & $(1.59, 25.32)$ & $54.39$ & $-104.79$ & $-101.05$ \\
Unit-Weibull$^\star$ & $(0.06, 5.15)$ & $58.41$ & $-112.81$ & $\mathbf{-109.07}$ \\
Unit-Gumbel type II$^\star$ & $(2.48, 0.02)$ & $57.70$ & $-111.41$ & $-107.66$ \\
Gumbel-Logistic Unit & $(0.51, 2.57)$ & $47.85$ & $-91.70$ & $-87.96$ \\
Unit-Fr\'echet & $(0.26, 2.23, 1.00)$ & $57.02$ & $-108.04$ & $-102.43$ \\
UBBS & $(0.50, 1.61, 1.99)$ & $55.19$ & $-104.37$ & $-98.76$ \\
UBBS1 & $(4.35, 5.00, 3.78, 0.99)$ & $57.34$ & $-106.69$ & $-99.20$ \\
Bimodal Beta & $(9.05, 26.87, 0.06, 3.22)$ & $58.41$ & $-108.83$ & $-101.34$ \\
\bottomrule
\end{tabular}
\end{table}

\begin{table}[H]
\centering
\small
\caption{Distance measures and residual diagnostics for the rock dataset}%: the integrated $L_1$ and $L_2$ distances and the supremum distance between the ECDF and the fitted CDF, the distance between the PIT and the uniform distribution, the Anderson--Darling statistic $A^2$, and the percentage of quantile residuals outside the 95\% envelope (Out). The smallest values are in boldface}
\label{tab:app_dist_rock}
\begin{tabular}{lrrrrrr}
\toprule
Model & $L_1$ & $L_2$ & Sup & PIT vs Unif & $A^2$ & Out (\%) \\
\midrule
UG & $0.324$ & $0.383$ & $0.615$ & $0.604$ & $31.80$ & $77.1$ \\
SUG & $0.346$ & $0.404$ & $0.638$ & $0.628$ & $36.71$ & $81.2$ \\
EUG & $0.031$ & $0.039$ & $0.106$ & $0.096$ & $0.52$ & $\mathbf{0.0}$ \\
TUG & $0.024$ & $0.031$ & $0.090$ & $0.080$ & $0.23$ & $\mathbf{0.0}$ \\
BUG & $0.186$ & $0.215$ & $0.351$ & $0.340$ & $10.09$ & $68.8$ \\
Bim-UG & $0.147$ & $0.169$ & $0.270$ & $0.260$ & $6.26$ & $58.3$ \\
Bim-EUG & $\mathbf{0.019}$ & $\mathbf{0.025}$ & $0.076$ & $0.066$ & $\mathbf{0.18}$ & $\mathbf{0.0}$ \\
Unit-Gumbel (Arslan) & $0.219$ & $0.261$ & $0.437$ & $0.426$ & $14.19$ & $66.7$ \\
Beta & $0.046$ & $0.057$ & $0.143$ & $0.132$ & $0.78$ & $2.1$ \\
Kumaraswamy & $0.060$ & $0.070$ & $0.153$ & $0.143$ & $1.29$ & $6.2$ \\
Logit-Normal & $0.037$ & $0.047$ & $0.125$ & $0.115$ & $0.52$ & $\mathbf{0.0}$ \\
Unit-Gompertz & $0.024$ & $0.029$ & $\mathbf{0.060}$ & $0.070$ & $0.36$ & $\mathbf{0.0}$ \\
Unit-Inverse Gaussian & $0.053$ & $0.065$ & $0.154$ & $0.144$ & $1.01$ & $4.2$ \\
Unit-Weibull & $0.020$ & $0.026$ & $0.083$ & $0.073$ & $0.19$ & $\mathbf{0.0}$ \\
Unit-Gumbel type II & $\mathbf{0.019}$ & $\mathbf{0.025}$ & $0.064$ & $\mathbf{0.063}$ & $0.23$ & $\mathbf{0.0}$ \\
Gumbel-Logistic Unit & $0.080$ & $0.090$ & $0.169$ & $0.159$ & $2.16$ & $18.8$ \\
Unit-Fr\'echet & $0.028$ & $0.037$ & $0.105$ & $0.095$ & $0.41$ & $\mathbf{0.0}$ \\
UBBS & $0.032$ & $0.037$ & $0.076$ & $0.082$ & $0.74$ & $2.1$ \\
UBBS1 & $0.037$ & $0.048$ & $0.127$ & $0.117$ & $0.48$ & $\mathbf{0.0}$ \\
Bimodal Beta & $0.024$ & $0.033$ & $0.092$ & $0.082$ & $0.23$ & $\mathbf{0.0}$ \\
\bottomrule
\end{tabular}
\end{table}

\begin{figure}[H]
\centering
\includegraphics[width=1.0\linewidth]{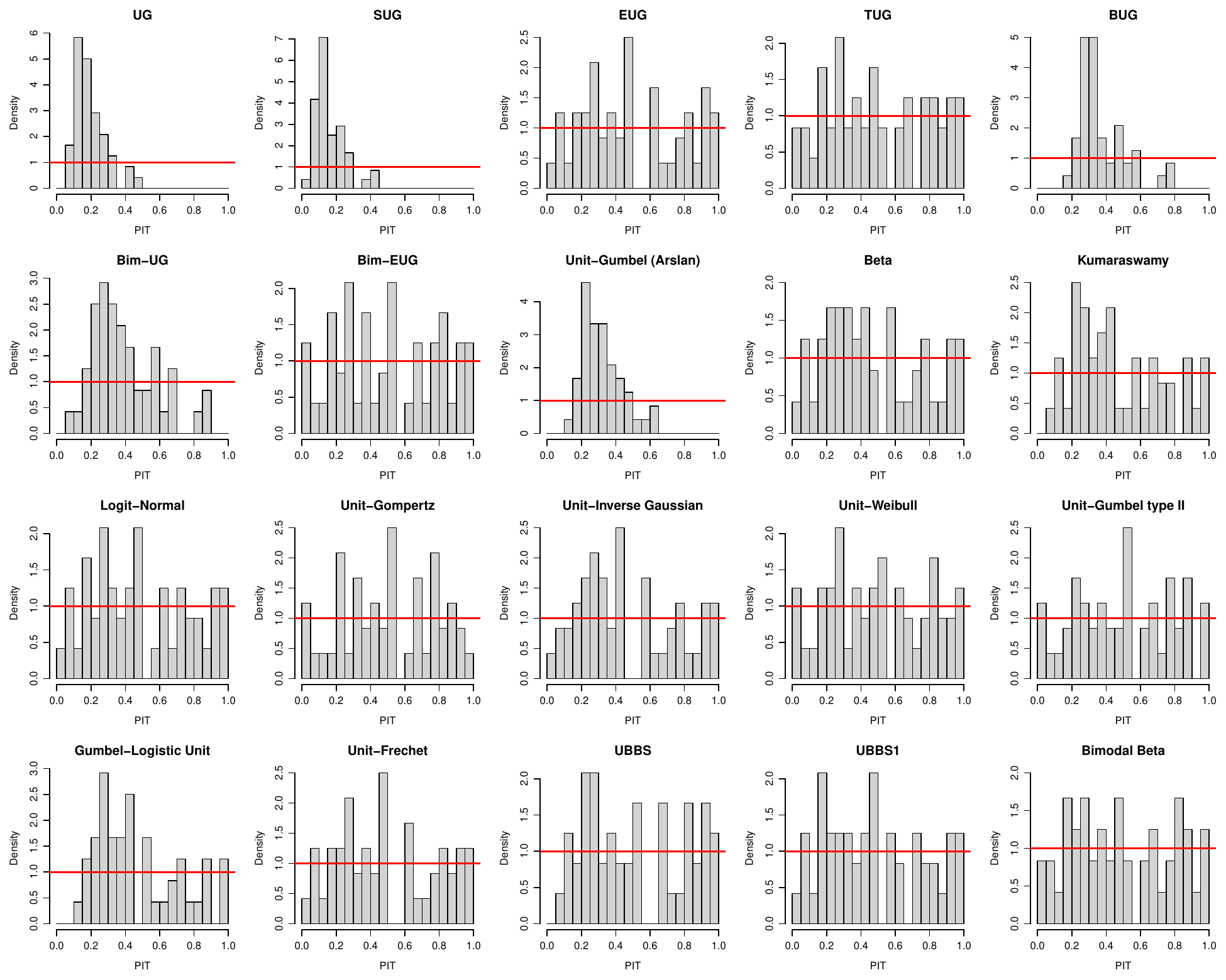}
\caption{PIT histograms for the fitted new models (first seven panels) and competing models for the rock dataset. Histograms closer to the reference uniform density (horizontal red line at 1) indicate a better fit}
\label{fig:app_rock_pit}
\end{figure}

\begin{figure}[H]
\centering
\includegraphics[width=1.0\linewidth]{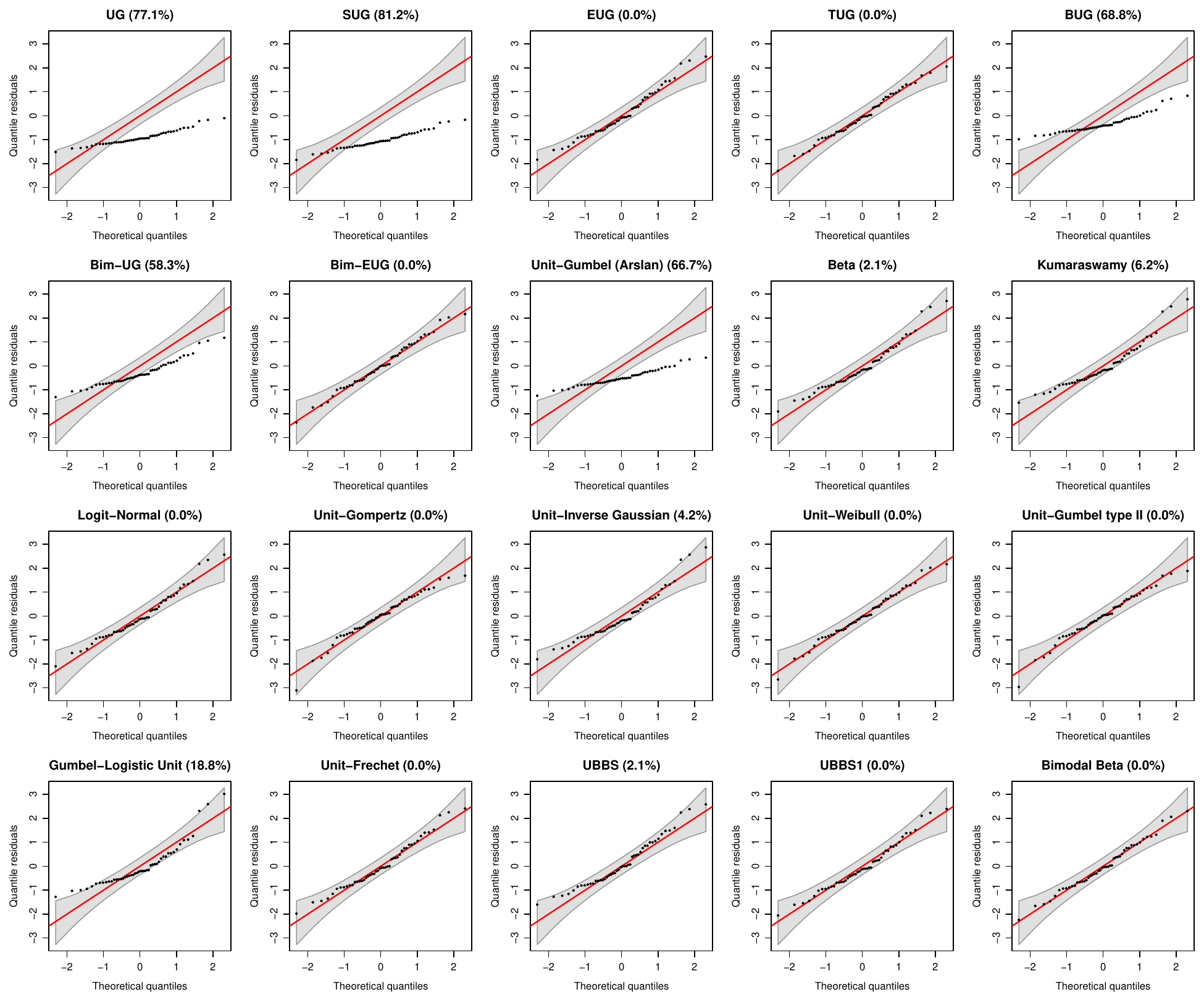}
\caption{Normal QQ plots of the quantile residuals for the fitted new models (first seven panels) and competing models for the rock dataset. In parentheses, the percentage of residuals outside the envelope}
\label{fig:app_rock_qq}
\end{figure}

\begin{table}[H]
\centering
\small
\caption{Parameter estimates and model selection (AIC and BIC) for the Catholic proportion dataset.} %The smallest AIC and BIC values are in boldface, and the four highlighted models (selection rule in Section~\ref{sec:app}) are marked with $^\star$}
\label{tab:app_fit_swiss}
\begin{tabular}{llrrr}
\toprule
Model & $\widehat{\bm{\theta}}^\top$ & $\ell(\widehat{\bm{\theta}})$ & AIC & BIC \\
\midrule
UG & $(2.94, 1.00)$ & $16.19$ & $-28.38$ & $-24.68$ \\
SUG & $(3.30, 1.00, 31.57)$ & $20.25$ & $-34.50$ & $-28.95$ \\
EUG & $(3.13, 1.00, 1.14)$ & $16.36$ & $-26.72$ & $-21.17$ \\
TUG & $(2.90, 1.00, 0.67)$ & $17.55$ & $-29.10$ & $-23.54$ \\
BUG & $(2.78, 1.00, -0.08)$ & $16.55$ & $-27.10$ & $-21.54$ \\
Bim-UG$^\star$ & $(2.09, 1.00, 0.04, 1.77)$ & $28.33$ & $-48.67$ & $-41.27$ \\
Bim-EUG$^\star$ & $(2.42, 1.00, 0.01, 1.75, 1.29)$ & $29.81$ & $-49.61$ & $-40.36$ \\
Unit-Gumbel (Arslan) & $0.37$ & $8.13$ & $-14.26$ & $-12.41$ \\
Beta & $(0.45, 0.52)$ & $13.23$ & $-22.46$ & $-18.76$ \\
Kumaraswamy & $(0.43, 0.56)$ & $12.35$ & $-20.70$ & $-17.00$ \\
Logit-Normal & $(-0.34, 2.79)$ & $18.60$ & $-33.20$ & $-29.50$ \\
Unit-Gompertz & $(1.09, 0.35)$ & $8.14$ & $-12.28$ & $-8.58$ \\
Unit-Inverse Gaussian & $(1.59, 0.08)$ & $-7.67$ & $19.35$ & $23.05$ \\
Unit-Weibull & $(0.81, 0.71)$ & $9.88$ & $-15.76$ & $-12.06$ \\
Unit-Gumbel type II & $(0.48, 0.45)$ & $22.79$ & $-41.57$ & $-37.87$ \\
Gumbel-Logistic Unit & $(2.16, 0.27)$ & $19.11$ & $-34.22$ & $-30.52$ \\
Unit-Fr\'echet & $(0.59, 0.35, 1.00)$ & $16.90$ & $-27.80$ & $-22.25$ \\
UBBS & $(0.95, 0.25, -2.75)$ & $31.09$ & $-56.19$ & $-50.64$ \\
UBBS1$^\star$ & $(1.25, 10.02, 0.58, 1.00)$ & $44.99$ & $\mathbf{-81.97}$ & $\mathbf{-74.57}$ \\
Bimodal Beta$^\star$ & $(0.92, 0.65, 0.01, 1.58)$ & $28.12$ & $-48.23$ & $-40.83$ \\
\bottomrule
\end{tabular}
\end{table}

\begin{table}[H]
\centering
\small
\caption{Distance measures and residual diagnostics for the Catholic proportion dataset.}%: the integrated $L_1$ and $L_2$ distances and the supremum distance between the ECDF and the fitted CDF, the distance between the PIT and the uniform distribution, the Anderson--Darling statistic $A^2$, and the percentage of quantile residuals outside the 95\% envelope (Out). The smallest values are in boldface}
\label{tab:app_dist_swiss}
\begin{tabular}{lrrrrrr}
\toprule
Model & $L_1$ & $L_2$ & Sup & PIT vs Unif & $A^2$ & Out (\%) \\
\midrule
UG & $0.100$ & $0.125$ & $0.248$ & $0.237$ & $3.57$ & $38.3$ \\
SUG & $0.121$ & $0.157$ & $0.297$ & $0.286$ & $5.78$ & $48.9$ \\
EUG & $0.106$ & $0.136$ & $0.269$ & $0.258$ & $4.19$ & $42.6$ \\
TUG & $0.081$ & $0.093$ & $0.158$ & $0.151$ & $2.73$ & $25.5$ \\
BUG & $0.091$ & $0.106$ & $0.205$ & $0.194$ & $2.93$ & $29.8$ \\
Bim-UG & $\mathbf{0.053}$ & $\mathbf{0.060}$ & $\mathbf{0.129}$ & $0.140$ & $1.57$ & $10.6$ \\
Bim-EUG & $0.058$ & $0.071$ & $0.131$ & $\mathbf{0.120}$ & $\mathbf{1.34}$ & $\mathbf{2.1}$ \\
Unit-Gumbel (Arslan) & $0.108$ & $0.127$ & $0.258$ & $0.269$ & $9.72$ & $44.7$ \\
Beta & $0.098$ & $0.116$ & $0.226$ & $0.216$ & $3.38$ & $38.3$ \\
Kumaraswamy & $0.103$ & $0.123$ & $0.237$ & $0.227$ & $3.78$ & $44.7$ \\
Logit-Normal & $0.092$ & $0.109$ & $0.207$ & $0.197$ & $3.06$ & $31.9$ \\
Unit-Gompertz & $0.108$ & $0.127$ & $0.257$ & $0.267$ & $9.60$ & $46.8$ \\
Unit-Inverse Gaussian & $0.174$ & $0.226$ & $0.424$ & $0.414$ & $13.46$ & $51.1$ \\
Unit-Weibull & $0.107$ & $0.126$ & $0.237$ & $0.226$ & $4.31$ & $55.3$ \\
Unit-Gumbel type II & $0.081$ & $0.096$ & $0.151$ & $0.161$ & $2.61$ & $25.5$ \\
Gumbel-Logistic Unit & $0.095$ & $0.120$ & $0.238$ & $0.228$ & $3.28$ & $34.0$ \\
Unit-Fr\'echet & $0.087$ & $0.100$ & $0.183$ & $0.172$ & $2.85$ & $34.0$ \\
UBBS & $0.122$ & $0.142$ & $0.232$ & $0.221$ & $4.10$ & $57.4$ \\
UBBS1 & $0.095$ & $0.106$ & $0.170$ & $0.159$ & $2.16$ & $17.0$ \\
Bimodal Beta & $0.061$ & $0.075$ & $0.138$ & $0.127$ & $1.50$ & $4.3$ \\
\bottomrule
\end{tabular}
\end{table}

\begin{figure}[H]
\centering
\includegraphics[width=1.0\linewidth]{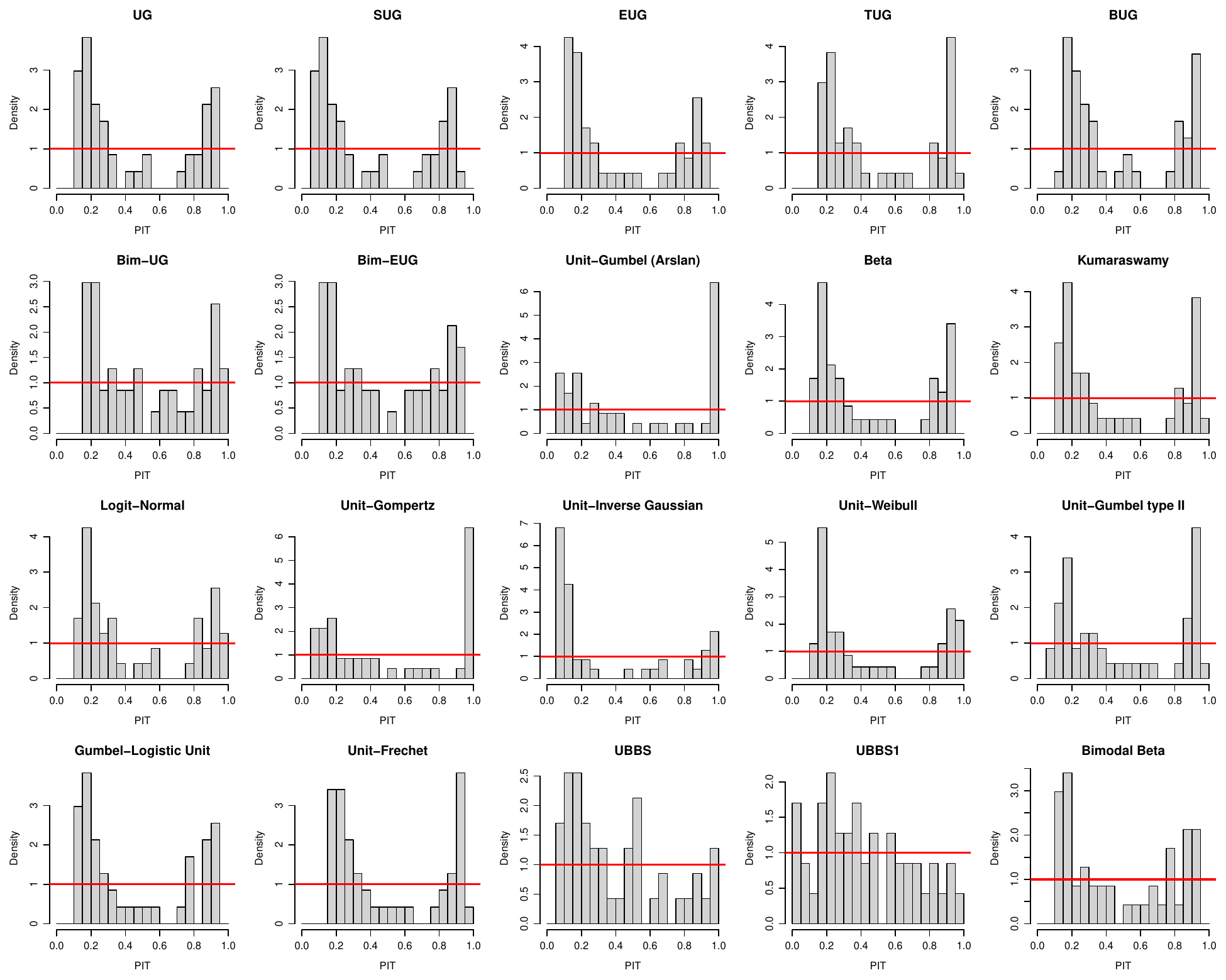}
\caption{PIT histograms for the fitted new models (first seven panels) and competing models for the Catholic proportion dataset. Histograms closer to the reference uniform density (horizontal red line at 1) indicate a better fit}
\label{fig:app_swiss_pit}
\end{figure}

\begin{figure}[H]
\centering
\includegraphics[width=1.0\linewidth]{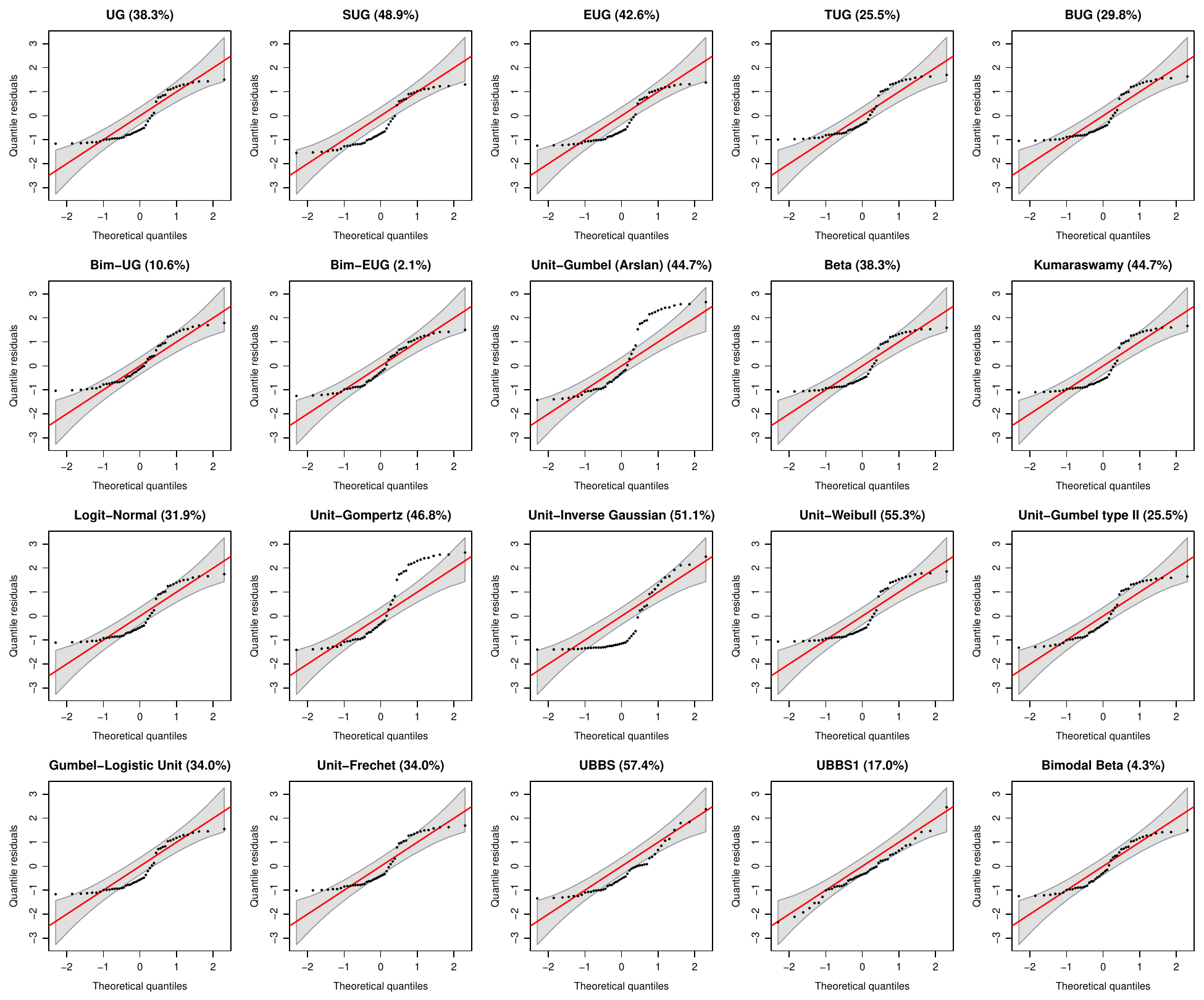}
\caption{Normal QQ plots of the quantile residuals for the fitted new models (first seven panels) and competing models for the Catholic proportion dataset. In parentheses, the percentage of residuals outside the envelope}
\label{fig:app_swiss_qq}
\end{figure}

\begin{table}[H]
\centering
\small
\caption{Parameter estimates and model selection (AIC and BIC) for the Old Faithful dataset.}%$$ The smallest AIC and BIC values are in boldface, and the four highlighted models (selection rule in Section~\ref{sec:app}) are marked with $^\star$}
\label{tab:app_fit_faithful}
\begin{tabular}{llrrr}
\toprule
Model & $\widehat{\bm{\theta}}^\top$ & $\ell(\widehat{\bm{\theta}})$ & AIC & BIC \\
\midrule
UG & $(3.27, 1.00)$ & $151.18$ & $-298.36$ & $-291.15$ \\
SUG & $(3.18, 1.00, 1.06)$ & $320.63$ & $-635.26$ & $-624.44$ \\
EUG & $(0.28, 1.00, 14.82)$ & $897.56$ & $-1789.13$ & $-1778.31$ \\
TUG & $(0.04, 0.08, -613.86)$ & $903.06$ & $-1800.12$ & $-1789.30$ \\
BUG & $(0.04, 0.08, 559.02)$ & $903.57$ & $-1801.13$ & $-1790.32$ \\
Bim-UG & $(2.64, 1.00, 0.00, 4.33)$ & $407.69$ & $-807.39$ & $-792.96$ \\
Bim-EUG$^\star$ & $(0.16, 1.00, 0.0015, 1.96, 15.67)$ & $932.53$ & $\mathbf{-1855.06}$ & $\mathbf{-1837.03}$ \\
Unit-Gumbel (Arslan) & $16.72$ & $661.83$ & $-1321.66$ & $-1318.05$ \\
Beta & $(533.44, 25.59)$ & $903.57$ & $-1803.13$ & $-1795.92$ \\
Kumaraswamy & $(113.04, 118.46)$ & $885.86$ & $-1767.72$ & $-1760.50$ \\
Logit-Normal & $(3.06, 0.21)$ & $898.73$ & $-1793.46$ & $-1786.25$ \\
Unit-Gompertz$^\star$ & $(0.0012, 132.06)$ & $916.55$ & $-1829.10$ & $-1821.89$ \\
Unit-Inverse Gaussian & $(0.05, 1.12)$ & $898.49$ & $-1792.98$ & $-1785.77$ \\
Unit-Weibull & $(1.67\times10^{8}, 6.34)$ & $918.09$ & $-1832.18$ & $-1824.97$ \\
Unit-Gumbel type II$^\star$ & $(6.19, 9.12\times10^{7})$ & $918.19$ & $-1832.39$ & $-1825.18$ \\
Gumbel-Logistic Unit & $(16.67, 3.38)$ & $871.16$ & $-1738.31$ & $-1731.10$ \\
Unit-Fr\'echet & $(20.95, 4.83, 1.00)$ & $893.47$ & $-1780.94$ & $-1770.12$ \\
UBBS & $(0.11, 0.04, -1.64)$ & $921.28$ & $-1836.57$ & $-1825.75$ \\
UBBS1 & $(3.61, 3.20, 0.04, 1.00)$ & $922.63$ & $-1837.25$ & $-1822.83$ \\
Bimodal Beta$^\star$ & $(846.99, 38.78, 0.00, 1.04)$ & $921.88$ & $-1835.76$ & $-1821.33$ \\
\bottomrule
\end{tabular}
\end{table}

\begin{table}[H]
\centering
\small
\caption{Distance measures and residual diagnostics for the Old Faithful dataset.}%: the integrated $L_1$ and $L_2$ distances and the supremum distance between the ECDF and the fitted CDF, the distance between the PIT and the uniform distribution, the Anderson--Darling statistic $A^2$, and the percentage of quantile residuals outside the 95\% envelope (Out). The smallest values are in boldface}
\label{tab:app_dist_faithful}
\begin{tabular}{lrrrrrr}
\toprule
Model & $L_1$ & $L_2$ & Sup & PIT vs Unif & $A^2$ & Out (\%) \\
\midrule
UG & $0.348$ & $0.426$ & $0.797$ & $0.799$ & $242.44$ & $90.8$ \\
SUG & $0.263$ & $0.322$ & $0.637$ & $0.639$ & $128.42$ & $87.1$ \\
EUG & $0.050$ & $0.058$ & $0.101$ & $0.100$ & $5.74$ & $55.9$ \\
TUG & $0.054$ & $0.064$ & $0.119$ & $0.117$ & $6.05$ & $60.3$ \\
BUG & $0.054$ & $0.064$ & $0.118$ & $0.116$ & $5.97$ & $59.9$ \\
Bim-UG & $0.237$ & $0.287$ & $0.568$ & $0.570$ & $103.35$ & $85.3$ \\
Bim-EUG & $\mathbf{0.016}$ & $\mathbf{0.021}$ & $\mathbf{0.053}$ & $\mathbf{0.051}$ & $\mathbf{0.84}$ & $\mathbf{4.0}$ \\
Unit-Gumbel (Arslan) & $0.227$ & $0.269$ & $0.464$ & $0.462$ & $89.70$ & $87.5$ \\
Beta & $0.054$ & $0.064$ & $0.118$ & $0.116$ & $5.97$ & $59.9$ \\
Kumaraswamy & $0.060$ & $0.072$ & $0.140$ & $0.138$ & $7.87$ & $50.7$ \\
Logit-Normal & $0.057$ & $0.068$ & $0.128$ & $0.126$ & $6.78$ & $61.8$ \\
Unit-Gompertz & $0.025$ & $0.032$ & $0.085$ & $0.087$ & $2.04$ & $18.4$ \\
Unit-Inverse Gaussian & $0.058$ & $0.069$ & $0.130$ & $0.128$ & $6.91$ & $62.1$ \\
Unit-Weibull & $0.036$ & $0.043$ & $0.089$ & $0.091$ & $3.13$ & $29.0$ \\
Unit-Gumbel type II & $0.036$ & $0.043$ & $0.089$ & $0.091$ & $3.09$ & $27.9$ \\
Gumbel-Logistic Unit & $0.065$ & $0.081$ & $0.155$ & $0.153$ & $9.86$ & $52.9$ \\
Unit-Fr\'echet & $0.053$ & $0.060$ & $0.105$ & $0.103$ & $6.37$ & $58.8$ \\
UBBS & $0.088$ & $0.103$ & $0.177$ & $0.175$ & $12.80$ & $71.3$ \\
UBBS1 & $0.077$ & $0.093$ & $0.163$ & $0.161$ & $10.19$ & $64.3$ \\
Bimodal Beta & $0.029$ & $0.034$ & $0.074$ & $0.080$ & $2.87$ & $20.6$ \\
\bottomrule
\end{tabular}
\end{table}

\begin{figure}[H]
\centering
\includegraphics[width=1.0\linewidth]{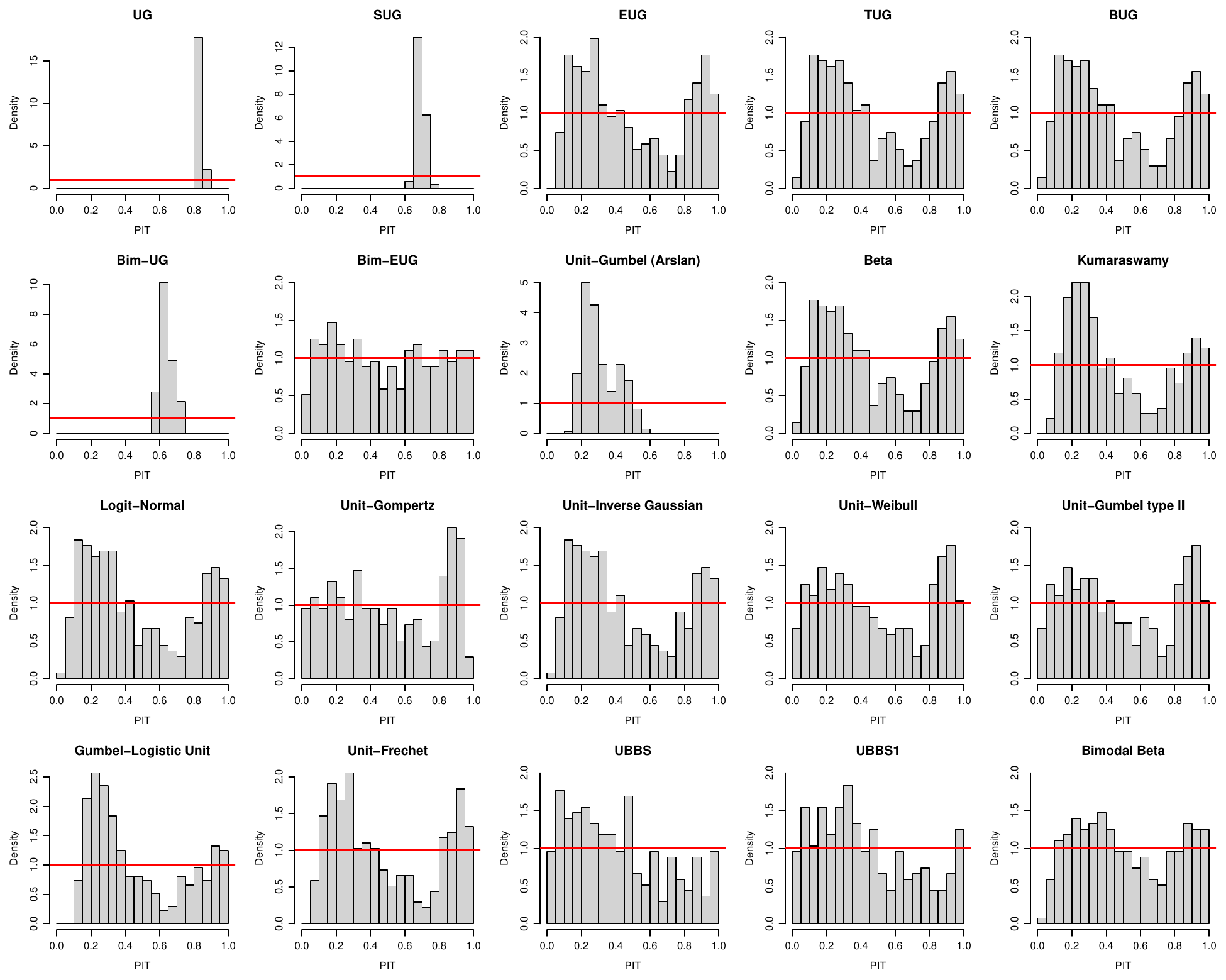}
\caption{PIT histograms for the fitted new models (first seven panels) and competing models for the Old Faithful dataset. Histograms closer to the reference uniform density (horizontal red line at 1) indicate a better fit}
\label{fig:app_faithful_pit}
\end{figure}

\begin{figure}[H]
\centering
\includegraphics[width=1.0\linewidth]{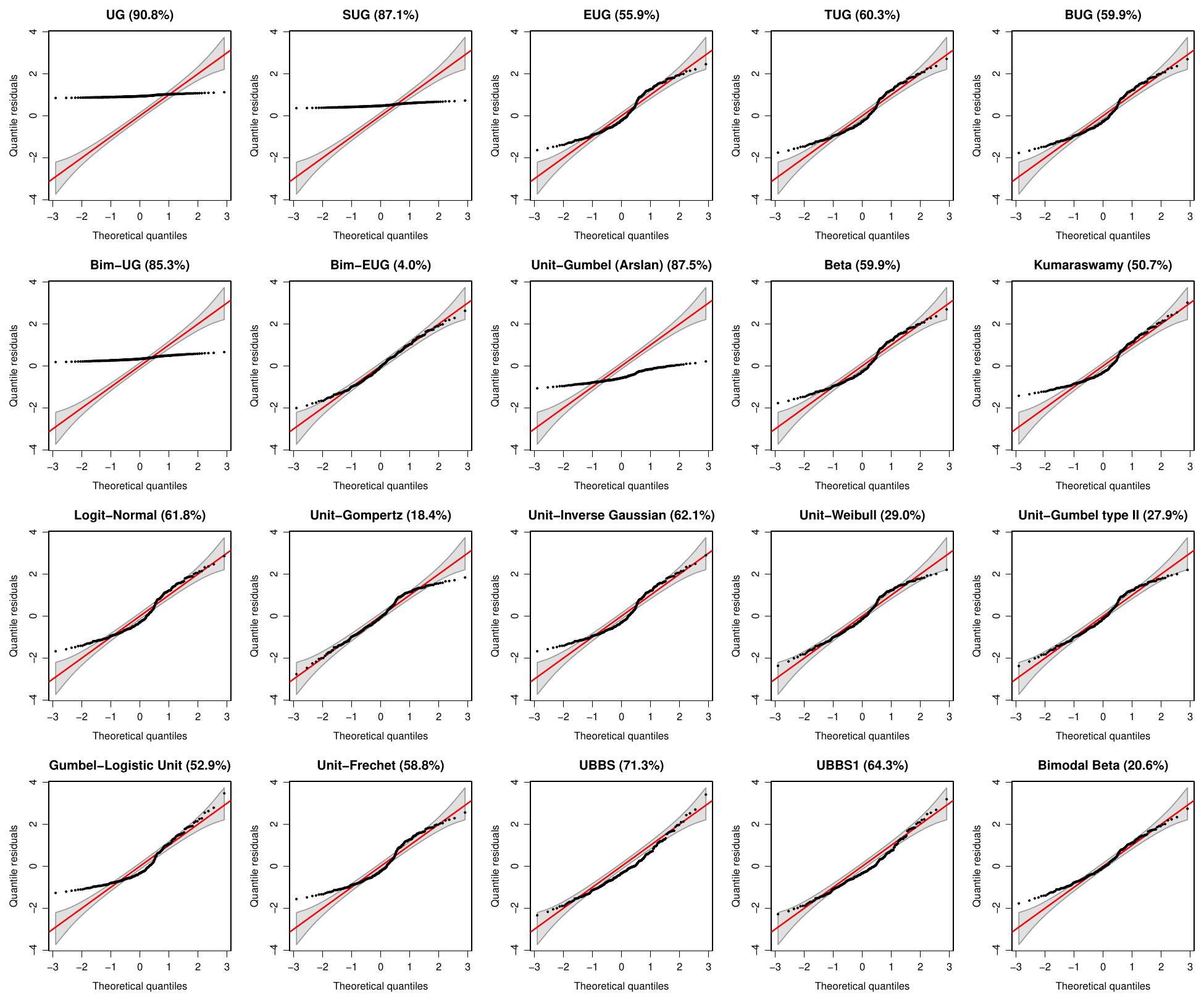}
\caption{Normal QQ plots of the quantile residuals for the fitted new models (first seven panels) and competing models for the Old Faithful dataset. In parentheses, the percentage of residuals outside the envelope}
\label{fig:app_faithful_qq}
\end{figure}

\begin{table}[H]
\centering
\small
\caption{Parameter estimates and model selection (AIC and BIC) for the AIS body-fat dataset. }%The smallest AIC and BIC values are in boldface, and the four highlighted models (selection rule in Section~\ref{sec:app}) are marked with $^\star$}
\label{tab:app_fit_ais}
\begin{tabular}{llrrr}
\toprule
Model & $\widehat{\bm{\theta}}^\top$ & $\ell(\widehat{\bm{\theta}})$ & AIC & BIC \\
\midrule
UG & $(2.14, 1.00)$ & $15.74$ & $-27.48$ & $-20.87$ \\
SUG & $(1.75, 1.00, 0.001)$ & $126.91$ & $-247.82$ & $-237.90$ \\
EUG & $(0.71, 1.00, 5.16)$ & $291.53$ & $-577.07$ & $-567.14$ \\
TUG & $(0.19, 0.00, -45.72)$ & $296.00$ & $-586.00$ & $-576.08$ \\
BUG & $(0.16, 1.00, 60.74)$ & $303.83$ & $-601.65$ & $-591.73$ \\
Bim-UG & $(1.58, 1.00, 0.00, 3.52)$ & $196.61$ & $-385.22$ & $-371.99$ \\
Bim-EUG$^\star$ & $(0.40, 1.00, 0.01, 2.05, 4.82)$ & $312.28$ & $-614.57$ & $-598.03$ \\
Unit-Gumbel (Arslan) & $4.55$ & $252.61$ & $-503.23$ & $-499.92$ \\
Beta & $(27.95, 4.37)$ & $294.66$ & $-585.32$ & $-578.71$ \\
Kumaraswamy & $(17.05, 6.36)$ & $297.24$ & $-590.48$ & $-583.86$ \\
Logit-Normal & $(1.96, 0.52)$ & $299.14$ & $-594.29$ & $-587.67$ \\
Unit-Gompertz & $(0.32, 8.18)$ & $264.11$ & $-524.23$ & $-517.61$ \\
Unit-Inverse Gaussian & $(0.15, 0.57)$ & $301.46$ & $-598.93$ & $-592.31$ \\
Unit-Weibull & $(46.64, 2.15)$ & $286.07$ & $-568.13$ & $-561.51$ \\
Unit-Gumbel type II & $(1.97, 27.93)$ & $284.03$ & $-564.06$ & $-557.44$ \\
Gumbel-Logistic Unit & $(6.48, 1.61)$ & $303.47$ & $-602.94$ & $-596.32$ \\
Unit-Fr\'echet & $(7.16, 1.88, 1.00)$ & $293.18$ & $-580.35$ & $-570.43$ \\
UBBS$^\star$ & $(0.28, 0.14, -1.35)$ & $316.33$ & $\mathbf{-626.65}$ & $\mathbf{-616.73}$ \\
UBBS1$^\star$ & $(1.80, 2.59, 0.15, 0.99)$ & $316.39$ & $-624.78$ & $-611.55$ \\
Bimodal Beta$^\star$ & $(64.02, 9.80, 0.00094, 1.16)$ & $314.25$ & $-620.49$ & $-607.26$ \\
\bottomrule
\end{tabular}
\end{table}

\begin{table}[H]
\centering
\small
\caption{Distance measures and residual diagnostics for the AIS body-fat dataset.}%: the integrated $L_1$ and $L_2$ distances and the supremum distance between the ECDF and the fitted CDF, the distance between the PIT and the uniform distribution, the Anderson--Darling statistic $A^2$, and the percentage of quantile residuals outside the 95\% envelope (Out). The smallest values are in boldface}
\label{tab:app_dist_ais}
\begin{tabular}{lrrrrrr}
\toprule
Model & $L_1$ & $L_2$ & Sup & PIT vs Unif & $A^2$ & Out (\%) \\
\midrule
UG & $0.324$ & $0.387$ & $0.667$ & $0.670$ & $144.80$ & $90.1$ \\
SUG & $0.243$ & $0.287$ & $0.481$ & $0.484$ & $77.44$ & $85.6$ \\
EUG & $0.042$ & $0.050$ & $0.093$ & $0.095$ & $3.16$ & $35.6$ \\
TUG & $0.043$ & $0.050$ & $0.097$ & $0.100$ & $3.06$ & $33.7$ \\
BUG & $0.023$ & $0.028$ & $0.069$ & $0.066$ & $1.38$ & $5.4$ \\
Bim-UG & $0.155$ & $0.177$ & $0.295$ & $0.302$ & $33.28$ & $82.7$ \\
Bim-EUG & $0.012$ & $0.016$ & $0.046$ & $0.044$ & $0.58$ & $3.0$ \\
Unit-Gumbel (Arslan) & $0.083$ & $0.113$ & $0.263$ & $0.261$ & $14.44$ & $37.6$ \\
Beta & $0.044$ & $0.052$ & $0.103$ & $0.105$ & $3.25$ & $33.7$ \\
Kumaraswamy & $0.043$ & $0.050$ & $0.093$ & $0.096$ & $3.09$ & $33.7$ \\
Logit-Normal & $0.040$ & $0.047$ & $0.086$ & $0.090$ & $2.68$ & $30.2$ \\
Unit-Gompertz & $0.049$ & $0.066$ & $0.176$ & $0.173$ & $6.20$ & $30.2$ \\
Unit-Inverse Gaussian & $0.038$ & $0.044$ & $0.082$ & $0.085$ & $2.42$ & $28.2$ \\
Unit-Weibull & $0.043$ & $0.054$ & $0.104$ & $0.107$ & $3.72$ & $34.7$ \\
Unit-Gumbel type II & $0.043$ & $0.055$ & $0.105$ & $0.107$ & $3.90$ & $35.1$ \\
Gumbel-Logistic Unit & $0.034$ & $0.041$ & $0.095$ & $0.093$ & $2.18$ & $18.8$ \\
Unit-Fr\'echet & $0.040$ & $0.047$ & $0.090$ & $0.088$ & $2.87$ & $32.7$ \\
UBBS & $0.026$ & $0.031$ & $0.064$ & $0.067$ & $1.27$ & $\mathbf{0.5}$ \\
UBBS1 & $0.024$ & $0.030$ & $0.065$ & $0.067$ & $1.08$ & $\mathbf{0.5}$ \\
Bimodal Beta & $\mathbf{0.011}$ & $\mathbf{0.014}$ & $\mathbf{0.039}$ & $\mathbf{0.036}$ & $\mathbf{0.50}$ & $2.5$ \\
\bottomrule
\end{tabular}
\end{table}

\begin{figure}[H]
\centering
\includegraphics[width=1.0\linewidth]{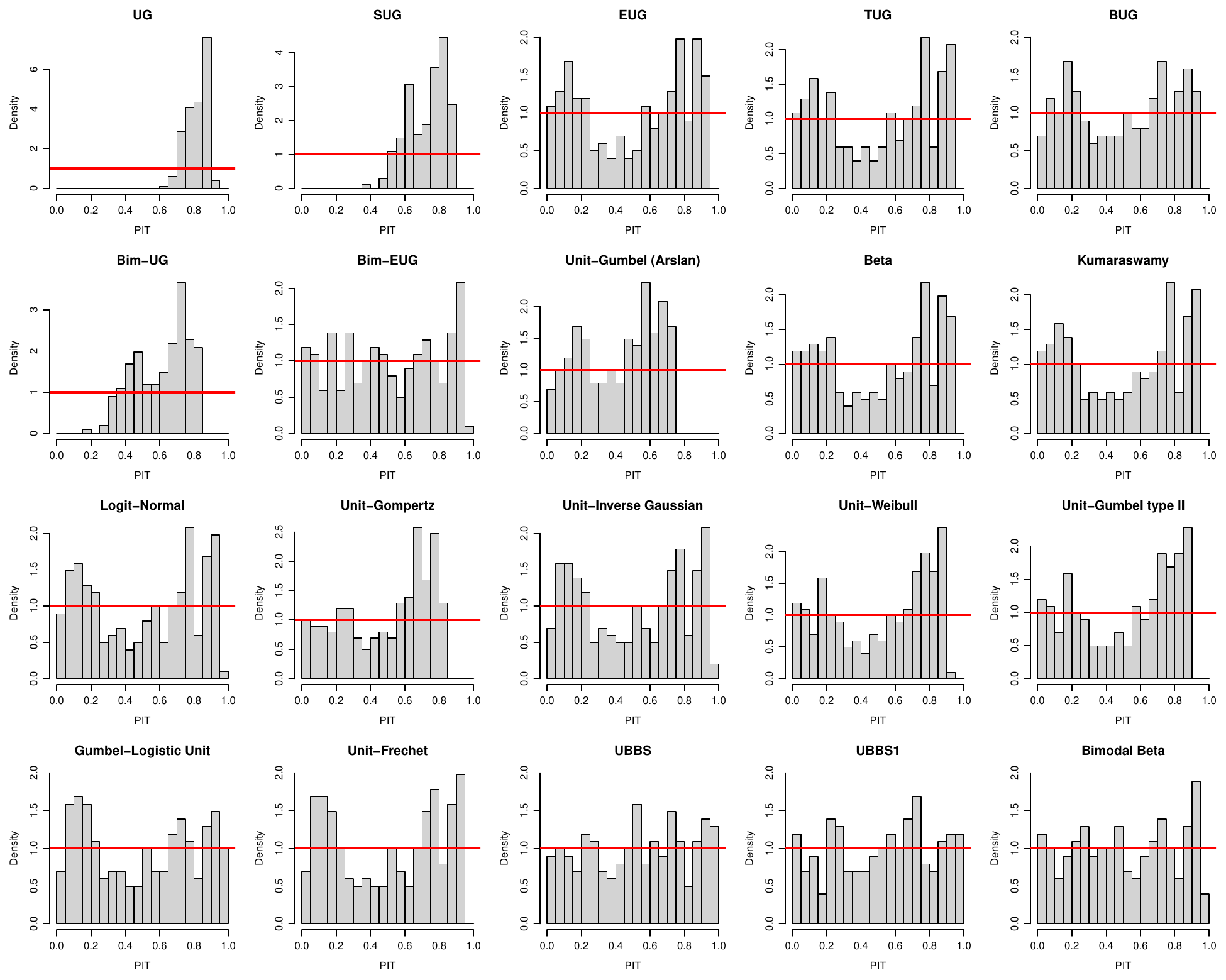}
\caption{PIT histograms for the fitted new models (first seven panels) and competing models for the AIS body-fat dataset. Histograms closer to the reference uniform density (horizontal red line at 1) indicate a better fit}
\label{fig:app_ais_pit}
\end{figure}

\begin{figure}[H]
\centering
\includegraphics[width=1.0\linewidth]{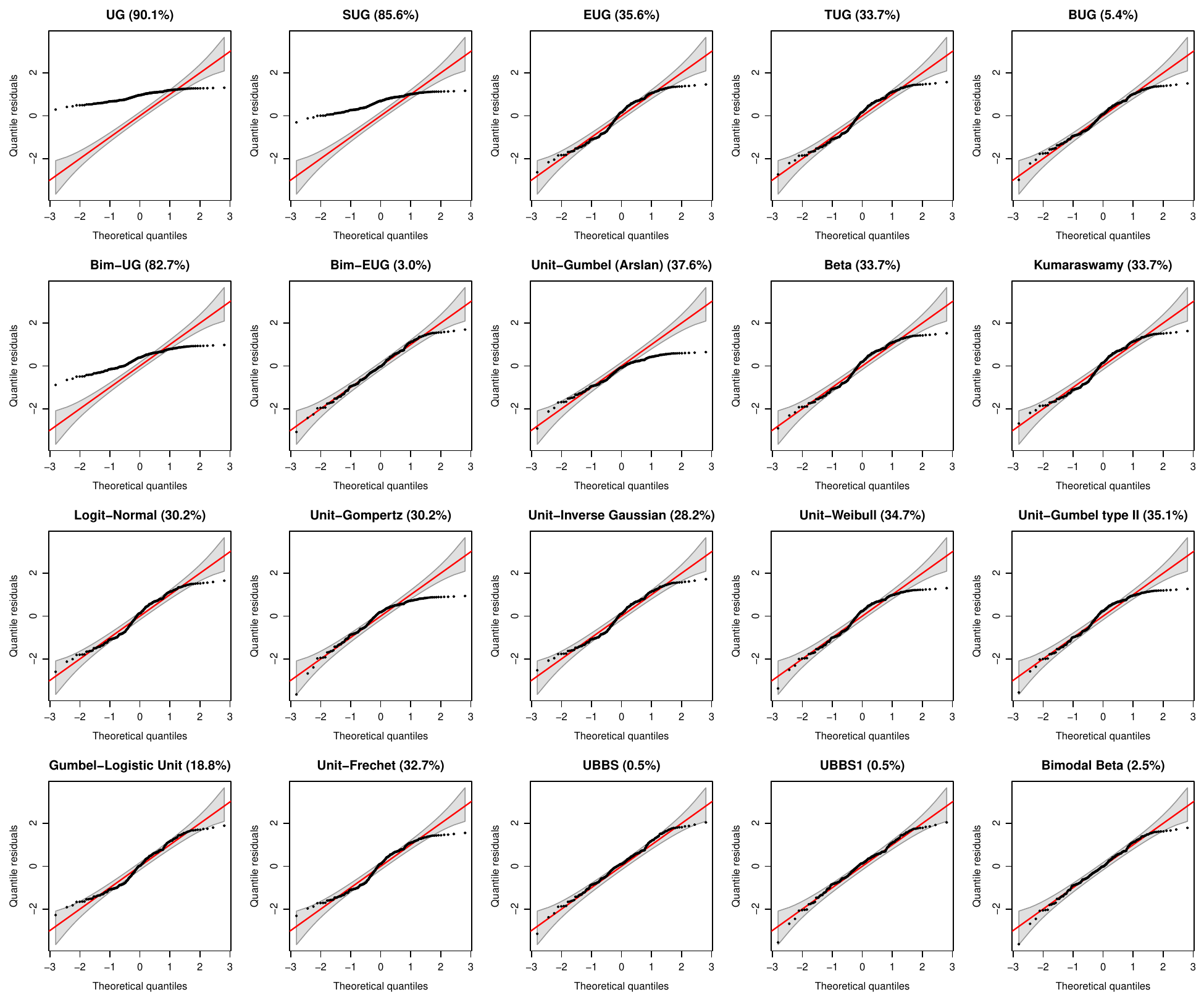}
\caption{Normal QQ plots of the quantile residuals for the fitted new models (first seven panels) and competing models for the AIS body-fat dataset. In parentheses, the percentage of residuals outside the envelope}
\label{fig:app_ais_qq}
\end{figure}
\end{appendices}

 		%

%\typeout{}
%\bibliography{ref}

\begin{thebibliography}{10}

{\bibitem[Alzaghal et al., 2025]{Alzaghal2025new}
Alzaghal, A., Aldeni, M. and Hamed, D., 2025. ``New families of the Gumbel distribution: Bimodality, regression, and applications''. {\it Hacettepe Journal of Mathematics and Statistics}, 54(6), pp. 2543--2566.}

\bibitem[Arslan, 2023]{Arslan2023new}
     Arslan, T., 2023. ``A new family of unit-distributions: Definition, properties and applications''. {\it TWMS Journal of Applied and Engineering Mathematics}. 13(2), pp. 782-791       
            %
 			%
 			%\bibitem[Bebbington et al., 2007]{Bebbington2007}
 			%Bebbington, M., Lai, C. D. and Zitikis, R. 2007.
 			%``A flexible Weibull extension.''
 			%{\it Reliability Engineering \& System Safety} 92:719--726.
 			%
 			%\bibitem[Bernardo and Smith, 1993]{Bernardo1993}
 			%Bernardo, J. M. and  Smith, A. F. M. 1993.  
 			%\emph{Bayesian Theory}, 
 			%Wiley. 
 			%%pp. 119, 431)
 			%
 			%\bibitem[Billingsley, 1969]{Billingsley1969}
 			%Billingsley, P., 1969, Convergence of Probability Measures,
 			%John Wiley \& Sons.
 			
 			
 			% \bibitem[Abbas and Tang, 2014]{AbbasTang14}
 			% Abbas, K. and Tang, Y., 2014. ``Objective Bayesian analysis of the Fréchet stress–strength model''. {\it Statistics \& Probability Letters,} 84, 169--175.
 			
 			
 			\bibitem[Bekker et al., 2014]{Bekker09}
 			Bekker, A., Roux, J. and Pham-Gia, T., 2009. ``The type I distribution of the ratio of independent ``Weibullized'' generalized beta-prime variables.'' {\it Statistical Papers}, 50(2), pp.323-338.
 			
 			% \bibitem[Benites et al., 2022]{Benites22}
 			% Benites, Y.R., Cancho, V.G., Ortega, E.M., Vila, R. and Cordeiro, G.M., 2022. ``A new regression model on the unit interval: properties, estimation, and application''. {\it Mathematics}, 10(17), p.3198.
 			
 			
 			% \bibitem[Bourguignon et al., 2024]{Bourguignon24}
 			% Bourguignon, M., Gallardo, D.I. and Saulo, H., 2024. ``Parametric quantile beta regression model''. {\it International Statistical Review}, 92(1), 106--129.
 			
 			
 			% \bibitem[Domma and Giordano, 2012]{domma2012stress}	
 			% Domma, F., Giordano, S., 2012.
 			% ``A stress--strength model with dependent variables to measure household financial fragility''. 
 			% Statistical Methods \& Applications. 21, 375-389. 
 			
 			\bibitem[Elshamy, 1992]{Elshamy1992}
 			Elshamy, M., 1992, 
 			Bivariate Extreme Value Distributions,
 			Volume 4444 de NASA Contractor Report.
 			
 			
 			
 			
 			\bibitem[Embrechts et al., 2013]{EmbrechtsKluppelbergMikosch13}  Embrechts, P., Klüppelberg, C. and Mikosch,  T., 2013, \textit{Modelling extremal events: For insurance and finance}, Springer Science \& Business Media.
 			
 			\bibitem[de Haan and Ferreira, 2006]{HaanFerreira06}  de Haan, L. and Ferreira, A. 2006, \textit{Extreme value theory: an introduction}, Springer.

 			\bibitem[{\color{red}Galambos, 1987}]{Galambos78}  Galambos, J., 1987, \textit{The asymptotic theory of extreme order statistics}, Krieger, R. E., Publishing Company.
 			
 			% \bibitem[Gemeay et al., 2024]{Gemeay24}
 			% Gemeay, A.M., Alsadat, N., Chesneau, C. and Elgarhy, M., 2024. ``Power unit inverse Lindley distribution with different measures of uncertainty, estimation and applications''. {\it AIMS Mathematics}, 9(8), pp.20976-21024.
 			
 			
 			% \bibitem[Ghitanya et al., 2019]{Ghitanya19}
 			% Ghitany, M.E., Mazucheli, J., Menezes, A.F.B. and Alqallaf, F., 2019. ``The unit-inverse Gaussian distribution: A new alternative to two-parameter distributions on the unit interval''. {\it Communications in Statistics-Theory and methods}, 48(14), 3423--3438.

{\bibitem[Ghitany et al., 2019]{Ghitany2019unit}
Ghitany, M.E., Mazucheli, J., Menezes, A.F.B. and Alqallaf, F., 2019. ``The unit-inverse Gaussian distribution: A new alternative to two-parameter distributions on the unit interval''. {\it Communications in Statistics -- Theory and Methods}, 48(14), pp.3423--3438.}

 \bibitem[Gumbel, 1935]{Gumbel1935valeurs}
Gumbel, E.J., 1935. ``Les valeurs extrêmes des distributions statistiques''. {\it In Annales de l'institut Henri Poincaré}. 5(2), pp. 115-158.            
            \bibitem[Gumbel, 1941]{Gumbel1941return}
Gumbel, E. J. 2014. ``The Return Period of Flood Flows''. {\it The Annals of Mathematical Statistics,} 12(2), pp. 163-190.

            
 			% \bibitem[Gumbel and Mustafi, 1967]{Gumbel1967}
 			% Gumbel, E.J. and Mustafi, C.K., 1967. ``Some analytical properties of bivariate extremal distributions''. {\it Journal of the American Statistical Association}, 62(318), 569--588.
 			
 			
 			% \bibitem[Hussein et al., 2023]{Hussein23}
 			% Hussein, M., Rodrigues, G.M., Ortega, E.M., Vila, R. and Elsayed, H., 2023. ``A New Truncated Lindley-Generated Family of Distributions: Properties, Regression Analysis, and Applications.'' {\it Entropy}, 25(9), p.1359.
 			
 			
 			
 			% \bibitem[Karakaya et al., 2024]{Karakaya24}
 			% Karakaya, K., Rajitha, C.S., Sağlam, Ş., Tashkandy, Y.A., Bakr, M.E., Muse, A.H., Kumar, A., Hussam, E. and Gemeay, A.M., 2024. ``A new unit distribution: properties, estimation, and regression analysis.'' {\it Scientific Reports}, 14(1), p.7214.
 			
 			
 			
 			% \bibitem[Kundu and Raqab, 2009]{KunduRaqab09}
 			% Kundu, D. and Raqab, M.Z., 2009. ``Estimation of $R= \mathbb{P}(Y< X)$ for three-parameter Weibull distribution''. {\it Statistics \& Probability Letters,} 79(17), 1839--1846.
 			
 			% \bibitem[Lima et al., 2024]{Lima24}
 			% Lima, R.K., Quintino, F.S., da Fonseca, T.A., de Sena Monteiro Ozelim, L.C., Rathie, P.N. and Saulo, H., 2024. ``Assessing the Impact of Copula Selection on Reliability Measures of Type $\mathbb{P}(X< Y)$ with Generalized Extreme Value Marginals.'' {\it Modelling}, 5(1), 180--200.
 			
{\bibitem[Johnson, 1949]{Johnson1949systems}
Johnson, N.L., 1949. ``Systems of frequency curves generated by methods of translation''. {\it Biometrika}, 36(1/2), pp.149--176.}

{\bibitem[Kotz and Nadarajah, 2000]{KotzNadarajah2000}
Kotz, S. and Nadarajah, S., 2000. \textit{Extreme Value Distributions: Theory and Applications}. Imperial College Press, London.}

{\bibitem[Kumaraswamy, 1980]{Kumaraswamy1980generalized}
Kumaraswamy, P., 1980. ``A generalized probability density function for double-bounded random processes''. {\it Journal of Hydrology}, 46(1--2), pp.79--88.}

\bibitem[Mai and Scherer, 2017]{Mai2017simulating}
Mai, J.F. and Scherer, M., 2017. ``Simulating copulas: stochastic models, sampling algorithms, and applications''. World Scientific Publishing Company, Vol. 6.


            
 			% \bibitem[Martínez-Flórez et al., 2022]{Martínez-Flórez22}
 			% Martínez-Flórez, G., Lemonte, A.J., Moreno-Arenas, G. and Tovar-Falón, R., 2022. ``The bivariate unit-sinh-normal distribution and its related regression model.'' {\it Mathematics}, 10(17), p.3125.
 			
 			
 			% \bibitem[Martínez-Flórez et al., 2024]{Martínez-Flórez24}
 			% Martínez-Flórez, G., Olmos, N.M. and Venegas, O., 2024. ``Unit-bimodal Birnbaum-Saunders distribution with applications.'' {\it Communications in Statistics-Simulation and Computation}, 53(5), pp.2173-2192.
 			
 			% \bibitem[Mazucheli et al., 2018]{Mazucheli18}
 			% Mazucheli, J., Menezes, A.F. and Dey, S., 2018. ``The unit-Birnbaum-Saunders distribution with applications.'' {\it Chilean Journal of Statistics}, 9(1), pp.47-57.
 			
 			
 			% \bibitem[Mazucheli et al., 2021]{Mazucheli21quantilereg}
 			% Mazucheli, J., Leiva, V., Alves, B. and Menezes, A.F., 2021. ``A new quantile regression for modeling bounded data under a unit Birnbaum–Saunders distribution with applications in medicine and politics.'' {\it Symmetry}, 13(4), p.682.
 			
 			

 			
 			% \bibitem[Nadarajah, 2003]{Nadarajah03}
 			% Nadarajah, S., 2003. ``Reliability for extreme value distributions''. {\it Mathematical and computer modelling,} 37(9-10), 915--922.
 			
{\bibitem[Mart\'inez-Fl\'orez et al., 2024]{MartinezFlorez2024unit}
Mart\'inez-Fl\'orez, G., Olmos, N.M. and Venegas, O., 2024. ``Unit-bimodal Birnbaum--Saunders distribution with applications''. {\it Communications in Statistics -- Simulation and Computation}, 53(5), pp.2173--2192.}

{\bibitem[Mazucheli et al., 2018]{Mazucheli2018unit}
Mazucheli, J., Menezes, A.F.B. and Ghitany, M.E., 2018. ``The unit-Weibull distribution and associated inference''. {\it Journal of Applied Probability and Statistics}, 13(2), pp.1--22.}

{\bibitem[Mazucheli et al., 2019]{Mazucheli2019unit}
Mazucheli, J., Menezes, A.F.B. and Dey, S., 2019. ``Unit-Gompertz distribution with applications''. {\it Statistica}, 79(1), pp.25--43.}

 			\bibitem[Nadarajah and Kotz, 2006]{NadarajahKotz06}
 			Nadarajah, S. and Kotz, S., 2006. ``On the Ratio of Fréchet Random Variables''. {Quality \& Quantity,} 40(5), 861–-868.
 			
 			 	 \bibitem[Nagy et al., 2023]{Nagy2023power}
Nagy, M., Gemeay, A.M., Rajitha, C.S., Karakaya, K., Sağlam, Ş., Mansi, A.H. and Kilai, M., 2023. ``Power unit Gumbel type II distribution: Statistical properties, regression analysis, and applications''. {\it AIP Advances}, 13(11).

	
 			% \bibitem[Nasiru et al., 2024]{Nasiru24}
 			% Nasiru, S., Chesneau, C. and Ocloo, S.K., 2024. ``The log-cosine-power unit distribution: A new unit distribution for proportion data analysis.'' {\it Decision Analytics Journal}, 10, p.100397.


 \bibitem[Otiniano et al., 2023]{Otiniano2023Bridging}
Otiniano, C.G., Silva, E.B., Matsushita, R.Y. and Silva, A., 2023. ``Bridging Extremes: The Invertible Bimodal Gumbel Distribution''. {\it Entropy}, 25(12), p.1598.

\bibitem[Pinheiro and Ferrari, 2016]{Pinheiro2016comparative}
Pinheiro, E.C. and Ferrari, S.L., 2016. ``A comparative review of generalizations of the Gumbel extreme value distribution with an application to wind speed data''. {\it Journal of Statistical Computation and Simulation}, 86(11), pp.2241-2261.
            
 			% \bibitem[Quintino et al., 2023]{Quintino23}
 			% Quintino, F.S., Oliveira, M., Rathie, P.N., Ozelim, L.C.S.M. and da Fonseca, T.A., 2024. ``Asset selection based on estimating stress-strength probabilities: The case of returns following three-parameter generalized extreme value distributions''. AIMS Math, 9, pp.2345-2368.
 			
 			% \bibitem[Quintino et al., 2024]{Quintino24estimation}
 			% Quintino, F.S., Rathie, P.N., Ozelim, L.C.D.S.M. and da Fonseca, T.A., 2024. ``Estimation of $\mathbb{P}(X< Y)$ Stress–Strength Reliability Measures for a Class of Asymmetric Distributions: The Case of Three-Parameter p-Max Stable Laws''. Symmetry, 16(7), p.837.
 			
 			% \bibitem[Ragab et al., 2024]{Ragab24}
 			% Ragab, I.E., Alsadat, N., Balogun, O.S. and Elgarhy, M., 2024. ``Unit extended exponential distribution with applications''. {\it Journal of Radiation Research and Applied Sciences}, 17(4), p.101118.
 			
 			
 			
 			%\bibitem[Rathie et al., 2023]{Rathie23}
 			%Rathie, P.N., Ozelim, L.C.D.S.M., Quintino, F. and Fonseca, T.A.D., 2023. ``On the Extreme Value H-Function''. {\it Stats}, 6(3), 802--811.

 			\bibitem[Resnick, 2008]{Resnick08} Resnick, S., 2008, \textit{Extreme values, regular variation, and point processes}, Springer Science \& Business Media.
 			
 			% \bibitem[Santoro et al., 2024]{Santoro24}
 			% Santoro, K.I., Gómez, Y.M., Soto, D. and Barranco-Chamorro, I., 2024. ``Unit-Power Half-Normal Distribution Including Quantile Regression with Applications to Medical Data''. {\it Axioms}, 13(9), p.599.

            \bibitem[Shafiq et al., 2023]{Shafiq2023flexible}
Shafiq, A., Sindhu, T.N., Hussain, Z., Mazucheli, J. and Alves, B., 2023. ``A flexible probability model for proportion data: Unit Gumbel type-II distribution, development, properties, different method of estimations and applications''. {\it Austrian Journal of Statistics}, 52(2), pp.116-140.

{\bibitem[Smithson and Verkuilen, 2006]{Smithson2006better}
Smithson, M. and Verkuilen, J., 2006. ``A better lemon squeezer? Maximum-likelihood regression with beta-distributed dependent variables''. {\it Psychological Methods}, 11(1), pp.54--71.}

\bibitem[Stojanović et al., 2024]{Stojanovic2024Gumbel}
Stojanović, V.S., Jovanović, M., Pažun, B., Langović, Z. and Grujčić, Ž., 2024. ``Gumbel–Logistic Unit Distribution with Application in Telecommunications Data Modeling''. Symmetry, 16(11), p.1513.

		
 			% \bibitem[Stojanović et al., 2024]{Stojanović24}
 			% Stojanović, V.S., Jovanović, M., Pažun, B. and Langović, Z., 2024. ``Gumbel–Logistic Unit Distribution with Application in Telecommunications Data Modeling.'' {\it Symmetry}, 16, 1513.
 			
 			% \bibitem[Stojanović et al., 2024b]{Stojanović2024Laplace}
 			% Stojanović, V.S., Jovanović Spasojević, T. and Jovanović, M., 2024. ``Laplace-Logistic Unit Distribution with Application in Dynamic and Regression Analysis''. {\it Mathematics}, 12(14), p.2282.

 \bibitem[Vila and Quintino, 2026]{Vila2025novel}
Vila, R. and Quintino, F., 2026. ``A novel unit-asymmetric distribution based on correlated Fréchet random variables''. {\it Quality \& Quantity}, {60}, pp.1443–1471.	
%DOI: \url{https://doi.org/10.1007/s11135-025-02298-1}
 	            
 			% \bibitem[Vila et al., 2024]{Vila24} Vila, R., Balakrishnan, N., Saulo, H., and Zörnig, P., 2024.
 			% ``Unit-log-symmetric models: characterization, statistical properties and their applications to analyzing an internet access data.''
 			% {\it Quality \& Quantity.} 
 			% 58, 4779–-4806.
 			
 			\bibitem[Vila et al., 2024b]{Vila24bimodalrates}
 			Vila, R., Alfaia, L., Menezes, A.F., Çankaya, M.N. and Bourguignon, M., 2024. ``A model for bimodal rates and proportions''. {\it Journal of Applied Statistics}, 51(4), pp.664-681.
 			
{\bibitem[Vila et al., 2025]{Vila24unitbs}
Vila, R., Saulo, H., Quintino, F. and Z\"ornig, P., 2025. ``A new unit-bimodal distribution based on correlated Birnbaum--Saunders random variables''. {\it Computational and Applied Mathematics}, 44(1), 83.}

 			
 			% \bibitem[Vila et al., 2024c]{Vila24bivariate}
 			% Vila, R., Balakrishnan, N., Saulo, H. and Zörnig, P., 2024. ``Family of bivariate distributions on the unit square: Theoretical properties and applications.'' {\it Journal of Applied Statistics}, 51(9), pp.1729-1755.
 			
 			% \bibitem[Vila et al., 2024d]{Vila24multivariate}
 			% Vila, R., Saulo, H., Santos, L., Monteiros, J. and Quintino, F., 2024. ``Family of multivariate extended skew-elliptical distributions: Statistical properties, inference and application.'' {\it arXiv preprint arXiv}:2408.17410.
 			
 			% \bibitem[Vila et al., 2025]{Vila24unitbs}
 			% % Vila, R., Saulo, H., Quintino, F. and Zörnig, P., 2024. A new unit-bimodal distribution based on correlated Birnbaum-Saunders random variables. arXiv preprint arXiv:2408.00100.
 			% Vila, R., Saulo, H., Quintino, F. and Zörnig, P., 2025. ``A new unit-bimodal distribution based on correlated Birnbaum-Saunders random variables''. Computational and Applied Mathematics, 44(1), p.83.
 			
 			%
 			%
 			%\bibitem[Burr, 1942]{Burr1942}
 			%Burr, I. W.  1942.
 			%``Cumulative frequency functions.''
 			%{\it Annals of Mathematical Statistics} 13(2):215--232.
 			%
 			%\bibitem[Cook, 2008]{Cook2008}
 			%Cook, J. D. 2008.
 			%\emph{Inverse gamma distribution}, 
 			%Online: \url{http://www. johndcook. com/inverse gamma.
 				%	pdf}, Technical. Report.
 			%
 			%\bibitem[Cheng and Beaulieu, 2001]{Cheng-Beaulieu2001}
 			%Cheng, J.  and Beaulieu, N. C. 2001.
 			%``Maximum-likelihood based estimation of the Nakagami m parameter.'' 
 			%{\it IEEE Communications Letters} 5(3):101--103.
 			%
 			%
 			%\bibitem[Cheng and Beaulieu, 2002]{Cheng-Beaulieu2002}
 			%Cheng, J.  and Beaulieu, N. C. 2002.
 			%``Generalized moment estimators for
 			%the Nakagami fading parameter.'' 
 			%{\it IEEE Communications Letters} 6(4):144--146.
 			%
 			%\bibitem[Dagum, 1975]{Dagum1975}
 			%Dagum, C. 1975.
 			%``A model of income distribution and the conditions of existence of moments of finite order.'' 
 			%{\it  Bulletin of the International Statistical Institute.  (Proceedings of the 40th Session of the ISI, Contributed Paper)} 46:199--205.
 			%
 			%\bibitem[Davidson and Daniel, 1974]{Davidson1974}
 			%Davidson, R. R. and  Daniel, D. L. 1974. 
 			%``Moment-type estimation in the exponential family.'' 
 			%{\it Communications in Statistics} 3(11):1101-1108.
 			%
 			%\bibitem[Dunbar, 1982]{Dunbar1982}
 			%Dunbar,  R. C. 1982.
 			%``Deriving the Maxwell Distribution''. 
 			%{\it Journal of Chemical Education} 59:22--23.
 			%
 			%\bibitem[Gompertz, 1825]{Gompertz1825}
 			%Gompertz, B. 1825.
 			%``On the nature of the function expressive of the law of human mortality and on the new model of determining the value of life contingencies.'' 
 			%{\it Philosophical Transactions of the Royal Society
 				%	of London}  115:513--585.
 			%
 			%\bibitem[Johnson et al., 1994]{Johnson1994}
 			%Johnson, N. L.,  Kotz, S. and  Balakrishnan, N. 1994.
 			%\emph{Continuous Univariate Distributions}. 
 			%New York: John
 			%Wiley \& Sons.
 			%
 			%\bibitem[Khan et al., 2008]{khan2008}
 			%Khan, M. S., Pasha, G. R. and Pasha, A. H. 2008.
 			%``Theoretical analysis of inverse Weibull distribution.''
 			%{\it WSEAS Transactions on Mathematics} 7(2):30--38.
 			%
 			%\bibitem[Kim and Jang, 2021]{Kim2021}	
 			%Kim, H.-M.  and  Jang, Y.-H. 2021.
 			%``New closed-form estimators for weighted Lindley distribution.'' 
 			%{\it Journal of the Korean Statistical Society} 50:580--606.
 			%%	
 			%%	DOI: \url{https://link.springer.com/article/10.1007/s42952-020-00097-y}
 			%
 			%\bibitem[Kim et al., 2022]{Kim2022}	
 			%Kim, H.-M., Kim, S., Jang, Y.-H. and Zhao, J. 2022.
 			%``New closed-form estimator and its properties.''
 			%{\it Journal of the Korean Statistical Society} 51: 47--64. 
 			%%	DOI: \url{https://doi.org/10.1007/s42952-021-00118-4}
 			%
 			%\bibitem[Laurenson, 1994]{Laurenson1994}
 			%Laurenson, D. 1994.
 			%\emph{Nakagami Distribution}.
 			%Indoor Radio Channel Propagation Modeling by Ray Tracing Techniques.
 			%
 			%\bibitem[Lee and Gross, 1991]{Lee1991}
 			%Lee, M.  and  Gross, A. 1991. 
 			%``Lifetime distributions under unknown environment.'' 
 			%{\it Journal of Statistical Planning and Inference
 				%} 29:137--143.
 			%
 			%\bibitem[Nadarajah and Kotz, 2005]{Nadarajah2005}
 			%Nadarajah, S.  and Kotz, S. 2005.
 			%``On some recent modifications of Weibull distribution.'' 
 			%{\it IEEE Transactions on Reliability} 54:561--562.
 			%
 			%\bibitem[Nascimento et al., 2014]{Nascimento2014}
 			%Nascimento, A. D. C., Bourguignon, M.,  Zea, L. M.,  Santos-Neto, M., Silva, R. B. and  Cordeiro, G. M. 2014.
 			%``The gamma extended Weibull family of distributions.''
 			%{\it Journal of Statistical Theory and Applications} 13(1):1--16.
 			%
 			%\bibitem[Nawa and Nadarajah, 2023]{Nawa2023}
 			%Nawa, V. M. and  Nadarajah, S. 2014.
 			%``New Closed Form Estimators for the Beta Distribution.''
 			%{\it Mathematics} 11:2799.
 			%
 			%
 			%\bibitem[Rahman et al., 2014]{Rahman2014}
 			%Rahman, G., Mubeen, S., Rehman, A. and Naz, M. 2014.
 			%``On $k$-Gamma and $k$-Beta Distributions and Moment Generating Functions.''
 			%{\it Journal of Probability and Statistics} 2014: Article ID 982013, 6 pages. 
 			%%	DOI: \url{ https://doi.org/10.1155/2014/982013}
 			%
 			%\bibitem[Ramos et al., 2016]{RLR2016}
 			%Ramos, P. L., Louzada, F. and Ramos, E. 2016.
 			%``An Efficient, Closed-Form MAP Estimator for Nakagami-m Fading Parameter.''
 			%{\it IEEE Communications Letters
 				%} 20(11):2328--2331.
 			%
 			%\bibitem[Ramos et al., 2018]{RLSL2018}
 			%Ramos, P. L., Louzada, F., Shimizu, T. K. O., Luiz, A. O. 2018.
 			%``The inverse weighted Lindley distribution: Properties, estimation and an application on a failure time data.''
 			%{\it Communications in Statistics - Theory and Methods} 48(10):2372--2389.
 			%
 			%\bibitem[Rayleigh, 1880]{Rayleigh1880}
 			%Rayleigh, J. W. S. 1880.
 			%``On the resultant of a large number of vibrations of the same pitch and of arbitrary phase.''
 			%{\it Philosophical Magazine Series} 5(10):73--78.
 			%
 			%\bibitem[Stacy, 1962]{Stacy1962}
 			%Stacy, E. W. 1962.
 			%``A Generalization of the Gamma Distribution.''
 			%{\it Annals of Mathematical Statistics} 33(3):1187--1192.
 			%
 			%\bibitem[Tamae et al., 2020]{Tamae2020}
 			%Tamae, H., Irie, K. and Kubokawa, T. 2020.
 			%``A score-adjusted approach to closed form estimators for the gamma and beta distributions.''
 			%{\it Jpn. J. Stat. Data Sci.} 3:543--561.
 			%
 			%		\bibitem[Vila et al., 2024a]{Vila2024}
 			%Vila, R., Nakano, E. and Saulo, H. 2024.
 			%``Closed-form estimators for an exponential family derived
 			%	from likelihood equations.''
 			%	{\it Preprint,} Avaliable at \url{https://arxiv.org/pdf/2405.14509}.
 			%
 			%
 			%	\bibitem[Vila et al., 2024b]{Vila2024b}
 			%Vila, R., Nakano, E. and Saulo, H. 2024.	
 			%	``Novel closed-form point estimators for a weighted exponential family derived from likelihood equations.''
 			%	{\it Stat} 13(3):e723.
 			%%		{\it Accepted for publication in STAT.} 
 			%%		Disponible at \url{https://arxiv.org/pdf/2405.16192}.
 			%%		%\url{}.
 			%	
 			%
 			%\bibitem[Xie et al., 2022]{Xie2022}
 			%Xie, M., Tang, Y. and  Goh, T. N. 2002.
 			%``A modified Weibull extension with bathtub-shaped failure rate function.''
 			%{\it Reliability Engineering \& System Safety}  76(3):279--285. 
 			%
 			%\bibitem[Ye and Chen, 2017]{YCh2016}
 			%Ye, Z-S. and Chen, N. 2017. 
 			%``Closed-Form Estimators for the
 			%Gamma Distribution Derived from Likelihood Equations.'' 
 			%{\it The American Statistician} 71: Issue 2.
 			%%	DOI: \url{http://dx.doi.org/10.1080/00031305.2016.1209129}
 			%
 			%\bibitem[Zhao et al., 2021]{Zhao2021}	
 			%Zhao, J.,  Kim, S. and Kim, H.-M. 2021.
 			%``Closed-form estimators and bias-corrected estimators for the Nakagami distribution.''
 			%{\it Mathematics and Computers in Simulation} 185:308--324.		
 			%	
 			%	
 			%
 			%	
 			%	
 			%	
 			%
 			%
 			%
 			%	
 			%
 			%
 			%%{\color{red}	
 				%%	\bibitem[Barreto-Souza and Lemonte, 2013]{Barreto-Souza2013}
 				%%	W. Barreto-Souza and A. Lemonte, 
 				%%	\emph{Bivariate Kumaraswamy distribution:
 					%%	properties and a new method to generate bivariate classes},
 				%%	Statistics 47 (2013), pp.1321--1342.
 				%%	
 				%%	\bibitem[\"Ozbilen and Genç, 2022]{Ozbilen2022}
 				%%	\"O. \"Ozbilen and A.$\dot{\text{I}}$. Genç, 
 				%%	\emph{A bivariate extension of the Omega distribution for two-dimensional proportional data}, 
 				%%	Mathematica Slovaca 72 (2022), pp. 1605--1622.
 				%%}
 			%%	
 			%%	\bibitem[Vila {\it et al.}, 2022]{Vila2022} 
 			%%	R. Vila, N. Balakrishnan, H. Saulo, and A. Protazio,  
 			%%	Bivariate log-symmetric models: Theoretical
 			%%	properties and parameter estimation.
 			%%	arXiv preprint arXiv:2211.13839, pp. 1--23, 2022.
 			%%	
 			%%	\bibitem[Arnold and Ng, 2011]{ArnoldNg2011}
 			%%	B.C. Arnold and H.K.T. Ng, 
 			%%	\emph{Flexible bivariate beta distributions},
 			%%	J. Multivariate Anal. 102 (2011), pp. 1194--1202.
 			%%	
 			%%	\bibitem[Nadarajah {\it et al.}, 2017]{Nadarajahetal2017}
 			%%	S. Nadarajah, S.H. Shih, and D.K. Nagar,
 			%%	\emph{A new bivariate beta distribution},
 			%%	Statistics 51 (2017), pp. 455--474.
 			%%	
 			%%	\bibitem[Martínez-Flórez {\it et al.}, 2022]{Martinez2022}
 			%%	G. Martínez-Flórez, A.J. Lemonte, G. Moreno-Arenas, and R.  Tovar-Falón,
 			%%	\emph{The bivariate unit-sinh-normal distribution and its related regression model},
 			%%	Mathematics 10 (2022), p. 3125.
 			%%	
 			%%	\bibitem[Heckman, 1979]{Heckman1979} 
 			%%	J.J. Heckman, 
 			%%	\emph{Sample selection bias as a specification error},
 			%%	Econometrica 47 (1979), pp. 153--161.
 			%%	
 			%%	\bibitem[Fang {\it et al.}, 1990]{Fang1990} 
 			%%	K.T. Fang, S. Kotz, and K.W. Ng, 
 			%%	\emph{Symmetric Multivariate and Related Distributions},
 			%%	Chapman and Hall, London, England, 1990.
 			%%	
 			%%	\bibitem[Kotz {\it et al.}, 2001]{Kotz2001} 
 			%%	S. Kotz, T.J. Kozubowski, and K. Podgórski, 
 			%%	\emph{The Laplace Distribution and Generalizations}, John Wiley \& Sons, New York, 2001.
 			%%	
 			%%	\bibitem[Balakrishnan and Lai, 2009]{Bala2009} 
 			%%	N. Balakrishnan and C-D. Lai, 
 			%%	\emph{Continuous Bivariate Distributions}, 
 			%%	Springer-Verlag, New York, 2009.
 			%%	
 			%%	{\color{red}
 				%%	\bibitem[Nelsen, 2006]{Nelsen2006}
 				%%	R.B. Nelsen, 
 				%%	\emph{An Introduction to Copulas}, 
 				%%	2nd edition. Springer-Verlag, New York, 2006.	
 				%%		
 				%%	\bibitem[Roncalli, 2020]{Roncalli2020}
 				%%	T. Roncalli,
 				%%	\emph{Copulas and Dependence Modeling},
 				%%	Handbook of Financial Risk Management,
 				%%	1st Edition, Chapman and Hall/CRC, Press, Boca Raton, Florida, 2020. 
 				%%	}
 			%%	
 			%%	\bibitem[Saulo {\it et al.}, 2023]{Saulo2022}
 			%%	H. Saulo, R. Vila, S.S. Cordeiro, and V. Leiva, 
 			%%	\emph{Bivariate symmetric Heckman models and their characterization},
 			%%	J. Multivariate Anal. 193 (2023) p. 105097.
 			%%	
 			%%	\bibitem[Abdous {\it et al.}, 2005]{Abdous2005} 
 			%%	B. Abdous, A.-L. Foug\`eres, and  K. Ghoudi,
 			%%	\emph{Extreme behaviour for bivariate elliptical distributions},
 			%%	Canad. J. Statist. 33 (2005), pp. 317--334.
 			%%	
 			%%	\bibitem[Deng and Yao, 2018]{dy:18}
 			%%	X. Deng and J. Yao,
 			%%	\emph{On the property of multivariate generalized hyperbolic distribution and the Stein-type inequality}.
 			%%	Comm. Statist. Theory Methods 47 (2018), pp. 5346--5356.
 			%%	
 			%%	\bibitem[Wang and Genton, 2006]{wg:06}
 			%%	Wang, J. and Genton, M.
 			%%	\emph{The multivariate skew-slash distribution}.
 			%%	J. Statist. Plann. Inference 136 (2006), pp. 209--220.
 			%%	
 			%%	\bibitem[Vanegas and Paula, 2016]{Vanegas2016} 
 			%%	L.H. Vanegas and G.A. Paula,
 			%%	\emph{Log-symmetric distributions: Statistical properties and parameter estimation},
 			%%	Braz. J. Probab. Stat. 30 (2016), pp. 196--220.
 			%%	
 			%%	\bibitem[James, 2004]{James2004} 
 			%%	B.R. James, 
 			%%	\emph{Probabilidade: um curso em nível intermediário}, 
 			%%	Projeto Euclides, Brazil, 2004.
 			%%
 			%%{\color{red}	
 				%%\bibitem[H\"ossjer and Sj\"olander, 2022]{Hossjer2022}
 				%%O. H\"ossjer and A. Sj\"olander,
 				%%\emph{Sharp lower and upper bounds for the covariance of bounded random variables},
 				%%Statist. Probab. Lett 182 (2022), pp. 109323.
 				%%
 				%%\bibitem[M\"akel\"ainen {\it et al.}, 1981]{Makelainen1981}
 				%%T. M\"akel\"ainen, K. Schmidt, and G.P.H. Styan, 
 				%%\emph{On the existence and uniqueness of the maximum likelihood estimate of a vector-valued parameter in fixed-size samples}, 
 				%%Ann. Statist. 9 (1981), pp. 758--767.
 				%%}
 			%%	
 			%%	\bibitem[Cox and Hinkley, 1974]{Cox1974} 
 			%%	D.R. Cox and D.V. Hinkley, 
 			%%	\emph{Theoretical Statistics},
 			%%	 Chapman and Hall, London, England, 1974.
 			%%	
 			%%	\bibitem[Davison, 2008]{Davison2008} 
 			%%	A.C. Davison, 
 			%%	\emph{Statistical Models}, Cambridge University Press, Cambridge, England, 2008.
 			%%	
 			%%	\bibitem[Meintanis, 2007]{Meintanis2007}
 			%%	S.G. Meintanis,
 			%%	\emph{Test of fit for {M}arshall-{O}lkin distributions with applications},
 			%%	J. Statist. Plann. Inference 137 (2007), pp. 3954--3963.
 			%%	
 			%%	\bibitem[Saulo {\it et al.}, 2022]{ssls:22}
 			%%	H. Saulo, A. Dasilva, V. Leiva, L. S\'anchez, and H.L. Fuente-Mella,
 			%%	\emph{Log-symmetric quantile regression models},
 			%%	Stat. Neerl. 76 (2022), pp. 124--163.     
 			%%     
 			%%    {\color{red} \bibitem[Govindarajulu, 2007]{gdl:07}
 				%%Z. Govindarajulu, 
 				%%\newblock {\em Nonparametric Inference}, 
 				%%\newblock World Scientific, Publishers, Singapore, 2007.}
 			%%
 			%%     \bibitem[Gradshteyn and Ryzhik, 2000]{Gradshteyn2000}
 			%%     I.S. Gradshteyn and I.M. Ryzhik,
 			%%     \emph{Table of Integrals, Series and Products},
 			%%     Academic Press, San Diego, 2000.
 			%
 		\end{thebibliography}

\end{document}